\documentclass[11pt]{article}

\usepackage[a4paper, margin=2.5cm]{geometry}   
\usepackage{microtype}                         

\usepackage{graphicx}  
\usepackage{pdfpages}  
\usepackage{booktabs}
\usepackage{array}
\usepackage{tabularx}
\usepackage{listings}
\usepackage{listings,xcolor}

\usepackage{newfloat}
\DeclareFloatingEnvironment[
  fileext=lod,
  name=Listing,
  listname={List of Listings},
  placement={!ht}
]{listing}

\usepackage{yamlcode}

\usepackage{textcomp} 

\usepackage{amsmath}
\usepackage{amssymb}
\usepackage[version=4]{mhchem}

\usepackage[section]{placeins}
\AddToHook{cmd/subsection/before}{\FloatBarrier}

\usepackage{authblk}

\usepackage[style=authoryear, maxcitenames=2, mincitenames=1,
            backend=biber, uniquelist=false]{biblatex}
\usepackage{xurl}
\usepackage{xr-hyper}
\usepackage{hyperref}
\usepackage{cleveref}

\newcommand{\code}[1]{\texttt{\detokenize{#1}}}
\newcommand{\kgeqfeed}{kg \ce{CO2}-eq $\text{MWh}_{\text{feedstock}}^{-1}$}

\title{Show Me the Maths: How Calliope Makes Energy System Models Transparent and Understandable}

\author[1,*]{Bryn Pickering}
\author[2]{Ivan Ruiz Manuel}
\author[3]{Antonio De Padova}
\author[2,*]{Stefan Pfenninger-Lee}

\affil[1]{Girton College, University of Cambridge \& Open Energy Transition (OET)}
\affil[2]{Faculty of Technology, Policy and Management, TU Delft}
\affil[3]{Energy Center Lab, Department of Energy, Politecnico di Torino}
\affil[*]{Corresponding authors:
  \href{mailto:bryn.pickering@openenergytransition.org}{bryn.pickering@openenergytransition.org},
  \href{mailto:s.pfenninger@tudelft.nl}{s.pfenninger@tudelft.nl}}

\date{December 2026 (preprint of submitted manuscript)}

\begin{document}

\maketitle

\begin{abstract}
Efforts to make energy system optimisation models more transparent have long focused on opening up only code and data. 
Yet a model's behaviour depends just as much on its mathematical formulation, which most frameworks mix with program code that is used for model building and solving, making the mathematics hard to interpret and modify.
The few frameworks with user-readable mathematics depend on proprietary modelling languages or are unable to state \textit{when} a constraint applies. 
Here, we present a declarative, YAML-based maths syntax, implemented in version 0.7 of the open-source Calliope framework. 
It is the sole source of truth for a model's entire formulation: input metadata and data checks, variables, constraints, the objective function, and post-processing. 
The syntax is human-readable, works with differently indexed input data, is readily extendable to meet study-specific requirements without redefining the base mathematics, enables study repeatability and auditability, and keeps documentation in step with formulation.
Because it is plain structured text, it can be cheaply validated, which also improves how large language models can work with energy system models.
We demonstrate the approach with two case studies.
The first tracks leakage of short-lived climate pollutants with a closed carbon balance to showcase the impact of high methane leakage rates and short GWP horizons on biogas-to-power supply chains. 
The second extends Calliope's single-period formulation with perfect foresight multi-period investment planning, showcasing how minimal additions to the maths enable the study of a new class of problems.
The cross-framework \code{mathspec} project is already building on our approach to bring it to other modelling frameworks.
With such tools now available, there is little reason left not to hold a model's mathematics to the same standard of openness as its code and data.

\end{abstract}

\section{Introduction}

Mathematical optimisation models are used extensively across climate mitigation and energy system planning in academia, industry, and policy advice. 
The findings from such models can directly and indirectly shape energy and climate policy \parencite{decarolis.etal_case_2012, gusheva.etal_does_2026}. 
This is one of the reasons for the attention recent work has put on openness, including of code and data \parencite{pfenninger.etal_opening_2018}.
These arguments are made not just in academia.
The European Union's revised trans-European energy infrastructure regulations will require that, by the early 2030s, infrastructure planning scenarios are openly available and that the software producing them be open-source \parencite{councilofthe.eu_proposal_2026}.
Internationally, the IEA has argued that open-source transmission models lead to lower cost of grid planning and reduce entry barriers \parencite{iea_financing_2026}.
However, open code and data are not fully sufficient: both input data and mathematical formulation drive model behaviour \parencite{vanouwerkerk.etal_comparing_2022, gils.etal_modelrelated_2022}, and the mathematical formulation must therefore also be understandable and accessible.
Yet less attention is usually paid to the mathematical formulation choices, such as how storage behaviour is modelled.
Furthermore, the choices made in the mathematical formulation of a model affect its computational tractability \parencite{tejada-arango.etal_debunking_2025}, which is a major problem for high-resolution sector-coupled energy system models \parencite{brochin.etal_harder_2024}. 
Finally, the understandability of policy-relevant models is particularly important \parencite{pfenninger_open_2024}, and access to its mathematical formulation is a key aspect of how transparent and understandable a model is.

Mathematical modelling languages such as GAMS, AMPL, or GNU Mathprog have long provided a way for users to formulate their model naturally \parencite{howells.etal_mosox_2026}, by directly writing mathematical equations interspersed with some control code such as conditionals, while also supplying methods to easily load large datasets into a model. 
However, with ever larger models, and ever more complex control logic, models written directly in such mathematical languages become increasingly difficult to maintain. 
For this reason, frameworks (such as PyPSA, \cite{brown.etal_pypsa_2018}, and Calliope, \cite{pfenninger.pickering_calliope_2018}) and model builders (such as VEDA or ANSWER, for TIMES) came into existence \parencite{loulou.etal_documentation_2016a}. 
These frameworks provide real-world components such as ``a power plant" or ``a transmission line", which make it easier for a user to build and maintain a system model. 
The framework's job is to map these real-world components into the mathematical formulation of the model. 
Added benefits of a framework are access to the existing ecosystems of a general-purpose language like Python, free licensing, and making collaborative software development practices easier \parencite{hart.etal_pyomo_2011,hilpert.etal_open_2018}.

However, they introduce a crucial issue: code (logic such as processing and loading data) is intertwined with mathematics (abstract formulations describing properties such as how supply and demand are linked in every spatial node of a model). 
This makes it difficult to understand, compare, and modify the mathematical formulation that these frameworks provide \parencite{pfenninger_open_2024,schivley.etal_process_2025} and carries the risk of inhibiting replication due to poor coding practices or version conflicts outside of the control of researchers \parencite{Trisovic.A.2022_LargescaleStudyResearch}.
Perhaps unsurprisingly, most review studies comparing different modelling frameworks have limited themselves to comparing high-level features rather than underlying mathematical formulation \parencite{hoffmann.etal_review_2024}.

How can ``code" be better separated from ``mathematics"? There are several approaches. 
Algebraic programming languages such as GNU Mathprog and GAMS make the mathematics readable, but tightly bind the modelling pipeline -- from data handling through to solving -- to their specific language.
For languages like GAMS, this means a lock-in to a proprietary tool.
Still, they remain closest to a human-readable mathematical formulation of a model. 
Development in this area is still ongoing.
For example, CVXLab built on the Python-based solver CVXPy \parencite{rocco_cvxlab_2026} and GEMS is a YAML graph-based modelling language for energy systems with space for defining mathematics in a readable text format \parencite{bittar2026gems}. 
Recent work on a fast compiler from GNU Mathprog into solver-ready matrices targets the weakness that these languages can sometimes be rather slow; a speed-up allows large models to be built directly in Mathprog rather than in a separate framework \parencite{howells.etal_mosox_2026}. 
There are also various approaches to serialise model instances into text formats for storage or exchange.
For example, the LP file format that many optimisation solvers support, older attempts such as the OSiL instance language \parencite{fourer.etal_osil_2010} or the more recent and better specified MathOptFormat format from JuMP \parencite{garcia.etal_mathoptinterface_2020}. 
However, these mix mathematics with data, so they quickly become unreadable for larger models. 
Furthermore, it is difficult or impossible to re-derive the abstract model formulation from the built instance, since higher-level information about the problem, such as the distinction between groups of technologies, may be lost. 
Another approach is documentation generators, which generate mathematical documentation from the code of a model, which are intended to at least prevent documentation from drifting from the actual model formulation. 
Examples are the MODEL2TEX feature in GAMS or the LaTeX printer in newer versions of Pyomo. 
More recently, LLMs have been used to generate model formulations directly from natural language (e.g. \cite{ahmaditeshnizi.etal_optimus_2024}). 
However, in absence of formal specifications, the result can be difficult to verify \parencite{refai.ahmed_peering_2025}). 
A machine-checkable specification of the maths would be valuable for verifying LLM-generated formulations, a point to which we will return in the discussion.

\begin{table}[htbp]
  \caption{Overview of established, open-source energy system modelling frameworks and how they handle changes to their underlying mathematical formulation.
  This is compared to the implementation of Calliope 0.7 described in this paper. 
  Sort order is alphabetical per tool after grouping by language and mathematics package.
  Tools were reviewed according to the state of default branch source code and documentation in December 2026.}
  \label{tab:approaches}
  \footnotesize
  \setlength{\tabcolsep}{4pt}
  \newcommand{\frameworkcite}[2]{\begin{tabular}[t]{@{}l@{}}#1\\#2\end{tabular}}
  \begin{tabularx}{\linewidth}{@{}
      l
      l
      >{\raggedright\arraybackslash}X
      @{}}
      \toprule
      \textbf{Name}
        & \textbf{Language (maths package)}
        & \textbf{Changing the maths} \\
      \midrule
      \frameworkcite{\textbf{Calliope} ($\leq$0.6)}{\cite{pfenninger.pickering_calliope_2018}} & Python (Pyomo) & Group constraints or edit the in-memory maths package object. \\
      \addlinespace
      \frameworkcite{\textbf{ETHOS.FINE}}{\cite{klutz.etal_ethosfine_2025}} & Python (Pyomo) & Edit the in-memory maths package object. \\
      \addlinespace
      \frameworkcite{\textbf{oemof.solph}}{\cite{krien.etal_oemofsolpha_2020}} & Python (Pyomo) & Custom Python components or Pyomo constraints. \\
      \addlinespace
      \frameworkcite{\textbf{Switch}}{\cite{johnston.etal_switch_2019}} & Python (Pyomo) & Edit the in-memory maths package object. \\
      \addlinespace
      \frameworkcite{\textbf{Temoa}}{\cite{hunter.etal_modeling_2013}} & Python (Pyomo) & Edit the Python source. \\
      \addlinespace
      \frameworkcite{\textbf{PyPSA}}{\cite{brown.etal_pypsa_2018}} & Python (linopy) & Edit the in-memory maths package object via a hook. \\
      \addlinespace
      \frameworkcite{\textbf{PREP-SHOT}}{\cite{liu.he_balancingoriented_2023}} & Python (PyOptInterface) & Edit the in-memory maths package object. \\
      \addlinespace
      \frameworkcite{\textbf{GenX}}{\cite{jenkins.sepulveda_enhanced_2017}} & Julia (JuMP) & Edit the in-memory maths package object. \\
      \addlinespace
      \frameworkcite{\textbf{SpineOpt}}{\cite{ihlemann.etal_spineopt_2022}} & Julia (JuMP) & Constraints using existing variables: database entries; new variables or objective terms: edit the in-memory maths package object via a hook. \\
      \addlinespace
      \frameworkcite{\textbf{Tulipa}}{\cite{siqueira.etal_tulipaenergymodeljl_2026}} & Julia (JuMP) & Edit the in-memory maths package object. \\
      \addlinespace
      \frameworkcite{\textbf{OSeMOSYS}}{\cite{howells.etal_osemosys_2011}} & GNU MathProg & Edit the model file. \\
      \addlinespace
      \frameworkcite{\textbf{Balmorel}}{\cite{wiese.etal_balmorel_2018}} & GAMS & Edit the GAMS source. \\
      \addlinespace
      \frameworkcite{\textbf{REMix}}{\cite{wetzel.etal_remix_2024}} & GAMS & Predefined building blocks or edit the GAMS source. \\
      \addlinespace
      \frameworkcite{\textbf{TIMES}}{\cite{loulou.labriet_etsaptiam_2008a}} & GAMS & Custom, constrainable ``indicator'' accounting variables or edit the GAMS source. \\
      \addlinespace
      \frameworkcite{\textbf{EnergyScope}}{\cite{limpens.etal_energyscope_2019}} & AMPL & Edit the AMPL source.\\
      \cmidrule[0.01em]{1-3}
      \frameworkcite{\textbf{Calliope} ($\geq$0.7)}{This paper} & Python (YAML math parser) & YAML math files. \\
      \bottomrule
  \end{tabularx}
\end{table}

Ultimately, no established open-source energy modelling frameworks cleanly separate mathematics from program logic or enable user-supplied mathematical additions as readable equations without requiring the framework source to be edited directly (see \Cref{tab:approaches}). 
Those that document approaches to user-supplied mathematics either expect them written in the source language (e.g., linopy for PyPSA) or as data table entries, in which the expressions are pieced out into columns, hindering interpretability (e.g., SpineOpt).
Here, we present an approach to retaining the strength of algebraic modelling languages, of having user-readable mathematics, in a modelling framework that cleanly separates the model code from the mathematical formulation. 
To do so, we build on the existing Calliope open-source energy system modelling framework and re-implement it around a YAML-based mathematical language. 
The result is that Calliope version 0.7 uses an open-source, declarative, and machine-checkable text representation as the sole source of truth for its entire mathematical formulation, including any user-supplied additions, modifications, or removals. 
As we will discuss further below, our approach is promising and already being further developed for use in other frameworks. 
The remainder of this paper is structured as follows. 
Section \ref{sec:yaml_math} introduces the YAML format for model mathematics developed for Calliope 0.7, describes the implementation and shows examples of its usability, as well as additional features such as automated documentation generated from the maths itself. 
Section \ref{sec:case_studies} describes two case studies showing how this approach enables otherwise-difficult modelling innovations in practice. 
Finally, section \ref{sec:discussion} puts this work in context of recent developments such as the rise of large language models (LLMs) and outlines next steps beyond Calliope itself.

\section{Implementation of YAML maths}
\label{sec:yaml_math}

The initial aim of the Calliope YAML mathematics implementation was to improve maintainability of the framework's core mathematics.
In particular, conditional dimensionality of data (``is efficiency indexed over time or not?") and a range of built-in but user-editable ``group" constraints (defined over custom groups of index items) had increased maintenance burden; they were frequently the source of arcane model failures and user frustration.
This led to four primary implementation goals. 
First, the core Calliope mathematics should be easy to maintain with minimal programming knowledge, that is, the mathematical formulation of Calliope should be as human-readable as possible. 
Second, the mathematics should be flexible with respect to the dimensionality of their input data. 
Third, they should be readily extendable beyond the built-in model formulation, allowing the maintenance burden to move from the source code to individual studies based on their study-specific additions to model logic.
Fourth, it should be possible to store a study's mathematical formulation alongside its input and results data, to enable study repeatability and comprehensive result auditability.
As development progressed, it became apparent that the YAML syntax would also enable other goals to be met. 
Two stand out in particular as additional improvements to the modelling process. 
First, post-solve analysis steps such as calculating a capacity factor can also be defined in the same syntax. 
Second, the mathematical formulation can be typeset directly from its YAML definition, to mitigate drift between the optimisation problem as applied and the mathematics as included in publications.
In this section, we describe the form of the YAML mathematical syntax developed to meet these goals.

\subsection{Maths syntax overview}

The Calliope YAML mathematics can be considered in three sections: the preamble, the core mathematics, and post-processing. 
Together, these act as the single source of truth for an optimisation problem, missing only the input data. 
We summarise each section in \Cref{tab:math-components}. 

\begin{table}[!htbp]
\centering
\footnotesize
\setlength{\tabcolsep}{4pt}
\begin{tabularx}{\linewidth}{@{}
    >{\ttfamily}r
    l
    >{\raggedright\arraybackslash\hsize=0.9\hsize}X
    >{\raggedright\arraybackslash\hsize=1.1\hsize}X
  @{}}
\toprule
\multicolumn{1}{@{}r}{\textbf{Top-level YAML key}} & \textbf{Section} & \textbf{Defines} & \textbf{Example} \\
\midrule
dimensions & P & Each dimension of the problem. & Timesteps, assets, nodes. \\
parameters & P & Numerical data of the problem. & Efficiency, maximum capacity. \\
lookups & P & Relational, topological, or condition-setting data of the problem. & Mapping hours to days, locations of assets, asset operational status. \\
checks & P & Pre-flight checks on input data. & Efficiency must be non-negative, rolling horizon dispatch cannot impose annual storage level wrapping. \\
variables & C & Each decision attribute of the system, for which you do not yet have a value. & Invested capacity, dispatch decisions, reservoir levels. \\
global\_expressions & C & Reusable expressions, combining parameters and / or variables. & Operational cost (dispatch $\times$ marginal cost). \\
constraints & C & Linear limits on decisions. & Nodal energy balance, capacity investment limits. \\
piecewise\_constraints & C & Piecewise approximations of nonlinear limits on decisions. & Part-load efficiency, investment learning curves, marginal cost curves. \\
objective & C & The aim of the model (via the objective function). & Minimise annualised operational and investment costs of a future energy system design. \\
postprocessing & PP & Expressions to compute following successful optimisation; can be nonlinear with respect to decision variables. & levelised cost of electricity, curtailment, Loss of load expectation. \\
\bottomrule
\end{tabularx}
\caption{Summary of Calliope YAML mathematics top-level keys.
Section abbreviations: P: preamble; C: core mathematics; PP: post-processing.}
\label{tab:math-components}
\end{table}

\subsubsection{Preamble}

In the preamble, the form of the inputs is described and validated (see \Cref{lst:preamble}).
This includes defining the \textbf{dimensions} over which the inputs and the mathematics are defined, the numerical input data (\textbf{parameters}) which will act as coefficients in the mathematical expressions, and all other data (\textbf{lookups}) which tie dimensions together or are used to switch constraints on and off. 
Since we separate mathematics and data, these definitions are only metadata: the names, descriptions, data type, etc. of the input data that the modeller will need to provide to implement the mathematics. 
In addition, the preamble includes the opportunity to define data checks, to warn or raise an error when there are inconsistencies in the input data that are incompatible with the mathematics. 
This can include simple ranges, such as that an efficiency parameter must lie between 0 and 1.
Perhaps more importantly, it can be used for checks specific to the model logic defined by the mathematical formulation, such as that the storage level of a technology should not wrap from the end back to the start of the time horizon when undertaking rolling-horizon optimisation (\code{operate} mode in Calliope). 
This enables the same mathematical definition to be more safely used with different models and datasets, as common incompatibilities will be caught early.

\begin{listing}[!ht]
  \begin{yamlcode}
dimensions:
  timesteps:
    title: Discrete time steps
    dtype: datetime
    ordered: true
    iterator: timestep  # used in typsetting
parameters:
  flow_cap_max:
    default: .inf
    title: Maximum rated flow capacity.
    description: >-
      Limits `flow_cap` to a maximum.
    unit: power.
lookups:
  active:
    dtype: bool
    default: false
    description: >-
      Whether a technology is defined with 
      particular carriers and at a particular node.
checks:
  parasitic_eff_range:
    where: flow_out_parasitic_eff <= 0 OR flow_out_parasitic_eff > 1
    message: Parasitic efficiencies must lie within (0, 1].
    errors: raise
  \end{yamlcode}
  \caption{Example of preamble definition in Calliope YAML maths syntax.}
  \label{lst:preamble}
\end{listing}

\subsubsection{Core mathematics}

The core mathematics follows the general form for mathematical optimisation problems: minimise f(X) (the \textbf{objective}) with respect to X (the \textbf{variables}) subject to Y (the \textbf{constraints}), given Z (the aforementioned \textbf{parameters}). 
An example of core mathematical definitions is visible in \Cref{lst:core-math}.
Each variable, constraint, and objective (a mathematical \textit{component}) is named by its YAML key so that it can be accessed by name later, or overridden by name when combining two YAML files together.
Mathematical components are N-dimensional; an entry will be created in the optimisation problem for each dimension member.
The dimensions over which a component is indexed are given as a list of the aforementioned dimension names.
In most optimisation problems, however, we do not want all combinations of the dimension members to be defined (e.g., not all modelled \textit{technologies} are present at every geographic \textit{node}).
Therefore, each component can be defined with a condition which specifies where the component should be defined in the multi-dimensional space.
Finally, for variables, the domain and bounds are given and, for constraints, the constraint expression is written out. 
Conditions and constraint expressions are written as user-readable strings which will be parsed according to a set of rules.
Conditions (which we call `where' strings) are written as references to input data, either querying whether input data exists (``only apply a land-use constraint where a land-use limit has been defined") or whether it matches a specific value (``only define a unit-commitment boolean variable where a unit commitment boolean lookup is \code{True}).
Multiple conditions can be linked together with `and' and `or' operators, negated with a `not' operator, and nested using parentheses.
Expressions are written in \textbf{constraints}, the \textbf{objective}, and \textbf{global expressions}, which are named expressions that can be reused in other expressions.
Expression terms may be parameters, variables, global expressions, or directly defined numerical data.
These terms can be connected using mathematical operators (\code{+}, etc.), parentheses, and, in constraints, comparison operators (\code{<=}, etc.).

When referencing other mathematical components in expressions, explicit reference to their dimensionality is not required. 
This means that a user does not need to define \texttt{dispatch[t, n, ts] * efficiency[t, n]}, or indeed an even more verbose variant like \texttt{dispatch[t in techs, n in nodes, ts in timesteps] * efficiency[t in techs, n in nodes]}. 
Rather, it is sufficient to write \texttt{dispatch * efficiency}. 
Each component is then implicitly expanded across the union of their dimensions, by dimension name.
This enables input data to be dynamically indexed: efficiency can be defined by the user as indexed over time or as a single static value, and no change to the mathematical expression is needed to accommodate this.
As we will see in Section \ref{sec:case_studies}, this also enables customisation of the built-in core mathematics: for example, the user can define a new dimension for investment periods, and all relevant expressions will automatically be expanded over it.

\begin{figure}
    \centering
    \includegraphics[width=1\linewidth]{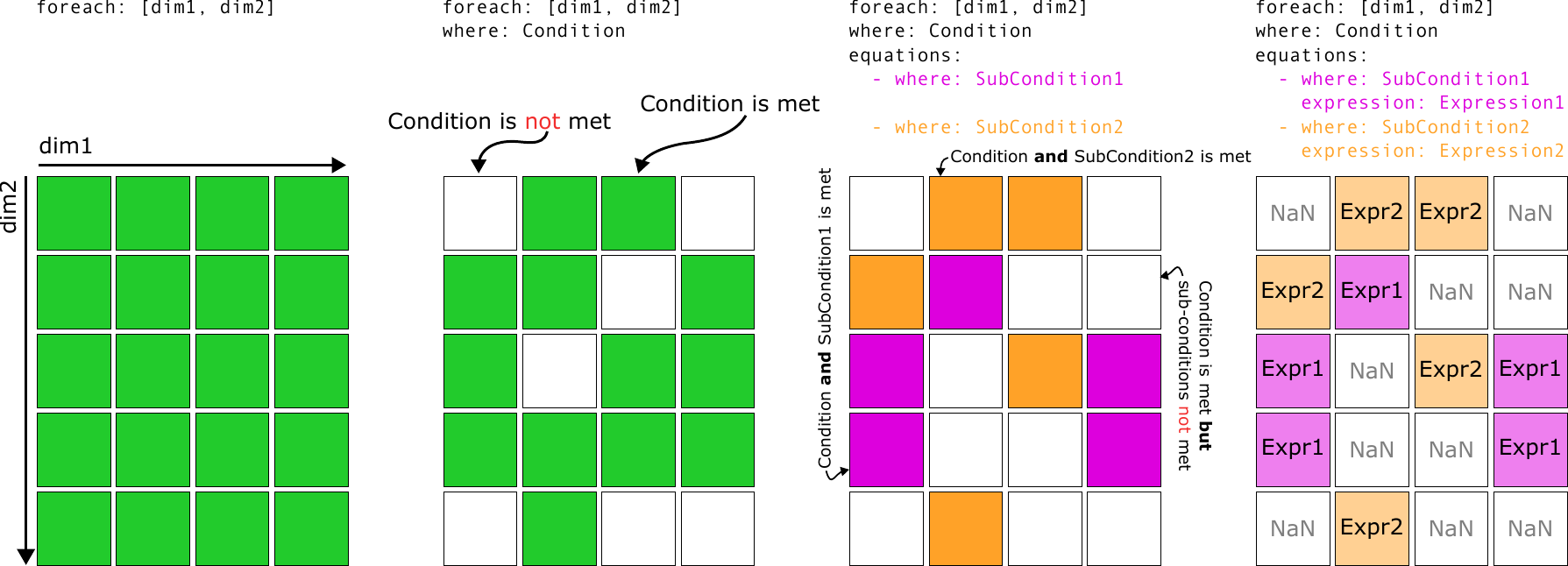}
    \caption{Visual representation of defining a constraint using Calliope maths syntax.}
    \label{fig:math-syntax}
\end{figure}

To keep constraints and objectives compact, they can accept multiple expressions separated by mutually exclusive conditions.
This matches \textit{cases} in standard mathematical formulations.
For instance, a storage constraint often has a different form in the first timestep of a series compared to all other timesteps.
Rather than defining \code{storage_balance_first_timestep} and \code{storage_balance_remaining_timesteps} constraints, a single \code{storage_balance} constraint with conditional cases linked to the time dimension can be defined.
This keeps the number of named constraints short, for ease of reference, and enables a single dual variable to be accessed for a constraint even when it has slightly different forms depending on the position along a dimension.
\Cref{fig:math-syntax} shows how these conditions lead to different expressions being applied in the same N-dimensional array.
For more advanced users, an additional section of the core mathematics allows piecewise linearised constraints to be defined.
This is a different section due to the different form of definition, see \ref*{lst:piecewise} for an example.

\begin{listing*}
  \begin{yamlcode}
variables:
  flow_out:
    title: Carrier outflow
    description: >-
      The outflow of a technology per timestep,
      also known as the flow discharged (from `storage` technologies)
      or the flow received (by `transmission` technologies) on a link.
    default: 0
    unit: energy
    foreach: [nodes, techs, carriers, timesteps]
    where: "carrier_out"  # a plain reference checks existence
    bounds:
      min: 0
      max: .inf
global_expressions:
  opex:
    title: Operational expenditure
    description: >-
      All costs incurred during technology operation.
    default: 0
    unit: currency
    foreach: [nodes, techs, costs, timesteps]
    # operators are shown in upper case for legibility.
    # `or` would also be parsed correctly.
    where: "cost_flow_in OR cost_flow_out"  
    equations:
      - expression: >-
          sum(cost_flow_out * flow_out, over=carriers) + 
          sum(cost_flow_in * flow_in, over=carriers)
constraints:
  opex_limit:
    description: Limit on operational expenditure
    foreach: [costs]
    where: opex_max OR opex_equals  
    equations:
      - where: opex_max
        expression: sum(opex, over=[nodes, techs, timesteps]) <= opex_max
      - where: opex_equals
        expression: sum(opex, over=[nodes, techs, timesteps]) == opex_equals
objectives:
  min_cost_optimisation:
    description: >-
      Minimise the total cost of installing and operating
      all technologies in the system.
    equations:
      - expression: >-
          sum(
            sum(cost, over=[nodes, techs])
            * objective_cost_weights,
            over=costs
          )
    sense: minimise
  \end{yamlcode}
  \caption{Example of core maths definition in Calliope YAML maths syntax.}
  \label{lst:core-math}
\end{listing*}

\subsubsection{Post-processing}

The final section of the maths is for post-processing.
This is a single section dedicated to expressions that a modeller will access only after the problem has been successfully solved.
Unlike global expressions, these postprocessing expressions may be nonlinear.
This enables the mathematics for analysing model results to live close to the core maths of the optimisation problem.
An example showing the calculation of capacity factors is given in \Cref{lst:postprocessed}.

\begin{listing}[!ht]
  \begin{yamlcode}
postprocessed:
  capacity_factor:
    title: Capacity factor
    description: >-
      The fraction of a technology's capacity that is utilised for
      carrier outflow in each time period.
    unit: unitless
    default: 0
    foreach: [nodes, techs, carriers, timesteps]
    where: flow_out AND flow_cap>0
    equations:
      - expression: flow_out / (flow_cap * timestep_resolution)
  \end{yamlcode}
  \caption{Example of postprocessed expression definition in Calliope YAML maths syntax.}
  \label{lst:postprocessed}
\end{listing}

\subsection{Building the optimisation problem}

\begin{figure}
    \centering
    \includegraphics[width=1\linewidth]{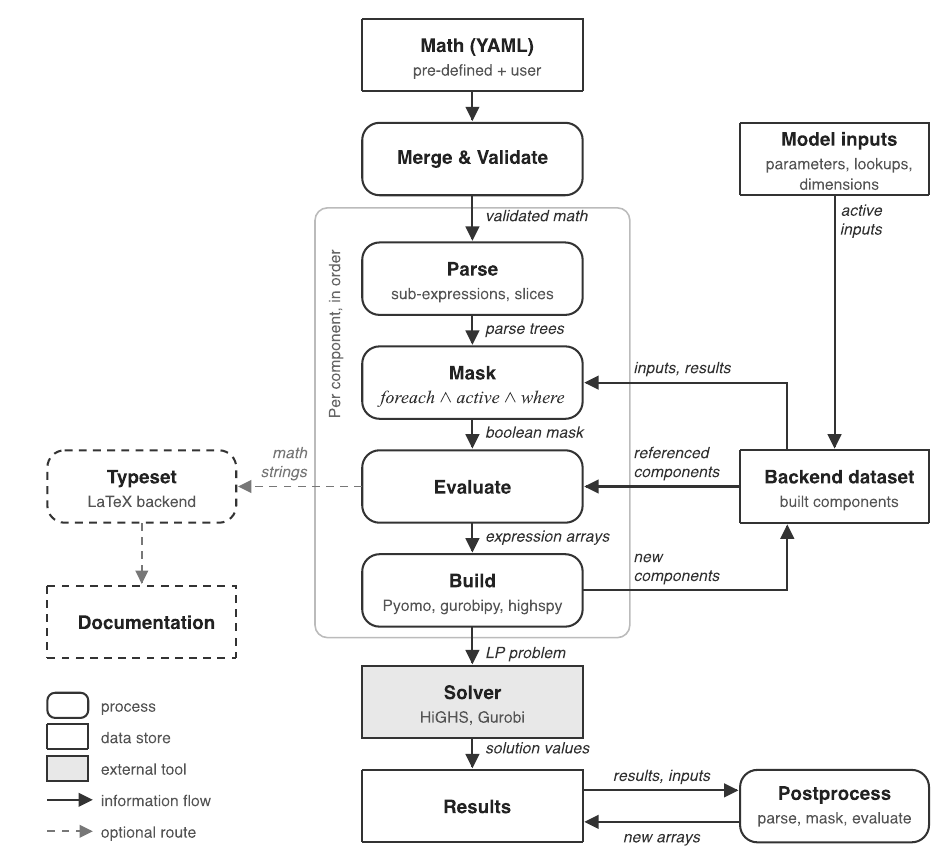}
    \caption{Flow diagram showing the technical implementation in Calliope to go from YAML maths and input data to a built and solved optimisation problem and/or a typeset LaTeX maths document.}
    \label{fig:math-yaml-to-LP}
\end{figure}

\Cref{fig:math-yaml-to-LP} shows the flow for moving from YAML mathematics and data through to a built and solved optimisation problem.
Before the memory-intensive process of evaluating the parsed abstract syntax tree (AST), the full YAML is validated against a schema and parsed to catch possible first-order issues, such as missing or misspelt keys or invalid data types.
Then, each mathematical component's condition is parsed and evaluated to create a boolean mask, which is applied when evaluating the parsed expression string.
The resulting N-dimensional array, containing as members either Python objects for the configured solver interface or empty (NaN) entries, is added to the \textit{backend} dataset. 
Currently, three solver interfaces are supported: Pyomo, for use with several solvers, and direct Gurobi and HiGHS interfaces.
This is a sequential process per component since components can reference preceding ones (e.g., a global expression's definition may be conditional on where a variable has been defined).
Once all components have been evaluated to arrays, the optimisation problem can be solved.
This could be directly via the interfaces provided by solver developers (for example, \code{gurobipy} or \code{highspy}), which is the most memory- and time-efficient approach, or via Pyomo, if a different solver is required.
Once solved, a result array is available with the solution for each decision variable and, optionally, if configured, for the dual variables of selected constraints.
A further round of condition and expression string parsing is then undertaken, to add the arrays generated during the post-processing step to the results.

\subsection{Auto-documenting mathematical model descriptions}

By design, the YAML mathematics syntax is human-readable.
However, it can still be beneficial to document it in a standard form to maximise transparency and identify errors in implementation.
To this end, in Calliope 0.7, it is possible to auto-generate documentation for a mathematical formulation without needing to solve the optimisation problem, or indeed evaluate the mathematics against input data.
As shown in \Cref{fig:math-yaml-to-LP}, this is possible by following the typesetting route in Calliope, whereby a LaTeX representation of the maths is generated.
This can be documented within a LaTeX (.tex), reStructuredText (.rst) or Markdown (.md) file, to be published within a framework's documentation or a study's appendix.
This route ensures that the published mathematical formulation cannot drift from the actual implementation of mathematics in the code, since they are not written out separately; one is always built from the other. 
This mechanism is used to ensure that the Calliope documentation is always fully up to date (see \url{https://calliope.readthedocs.io/en/v0.7.0/math/base/}).

\section{Case studies}
\label{sec:case_studies}

We now turn to two case studies that demonstrate how the YAML mathematics syntax introduced above can be used in practice to rapidly extend a model. 
The first case study demonstrates the tracking of short-lived climate pollutants. 
It requires additional parameters and expressions to accurately track aspects like leakage rates, capture rates, and global warming potential (GWP). 
The second case study shows an implementation of investment optimisation through time, with a perfect foresight approach.
It requires, amongst other additions, the introduction of new model dimensions and variables to track commissioning and decommissioning of assets, while allowing the temporal resolution of system operation to vary across the planning horizon.

\subsection{Tracking greenhouse gas emissions beyond \ce{CO2}}
\label{sec:case_study_1}

Net-zero energy system models often rely on the production of ``carbon-neutral" energy carriers, such as renewable \ce{CH4} or \ce{H2}, in their proposed strategies \parencite{Pickering.B.2022_DiversityOptionsEliminate,Hofmann.F.2025_H2CO2Network}.
However, there have been increasing concerns on the impact that the eventual leakage of these gases could have on the atmosphere \parencite{Grubert.E.2020_ScaleRenewableNatural, Ocko.IB.2022_ClimateConsequencesHydrogen}, as both \ce{CH4} and \ce{H2} are powerful short-lived climate pollutants (SLCPs).
Energy system models assessing technological trade-offs involving these gases must contend with challenges that go beyond the mathematics found in typical model formulations, which often only account for \ce{CO2} emissions or neglect leakage of SLCPs.

\subsubsection{Challenges in estimating the impacts of short-lived pollutants}

In this example, we will showcase how Calliope's flexible mathematics can embed formulae that handle three challenges related to SLCPs in energy models: (1) enabling comparisons across different Global Warming Potential (GWP) horizons per emitted gas, (2) adjusting reference technology performance with empirical emission statistics, and (3) endogenously accounting for the stoichiometry of carbon emissions in order to comply with the stated goal of carbon neutrality.

The first challenge is that the lifetime of \ce{CH4} and \ce{H2} in the atmosphere fundamentally differs from that of \ce{CO2}, which for practical purposes remains in it indefinitely \parencite{Rodhe.H.1990_ComparisonContributionVarious, Duan.L.2023_CommentClimateConsequences}.
To contend with this, models often rely on metrics like the GWP, which translates a given emitted mass of a non-\ce{CO2} gas into an expected \ce{CO2}-equivalent effect at a given time horizon.
Studies often use horizons of 100 (GWP100) or 20 (GWP20) years when assessing the impacts of \ce{CH4} or \ce{H2} \parencite{Sun.T.2024_ClimateImpactsHydrogen}, which correspond to a GWP100 of 28 and a GWP20 of 81 for \ce{CH4} \parencite{Mar.KA.2022_CO2EquivalenceImpacts}, and a GWP100 of 11 and a GWP20 of 33 for \ce{H2} \parencite{Ocko.IB.2022_ClimateConsequencesHydrogen}.
The choice of GWP horizon is often a key sensitivity in modelling exercises, and the subject of many criticisms in the climate and energy modelling communities \parencite{Lynch.J.2020_DemonstratingGWPMeans}.
Therefore, formulations allowing higher granularity in the choice of GWP stand to benefit research efforts.

The second challenge relates to the high uncertainty in emission factors for \ce{CH4} and \ce{H2} infrastructure \parencite{Balcombe.P.2017_NaturalGasSupply, Esquivel-Elizondo.S.2023_WideRangeEstimates}, which often stems from system boundaries that differ and are hard to harmonise, and from a lack of transparency in key parameters \parencite{Grubert.EA.2019_ThreeConsiderationsModeling}.
This could explain why widely used reference datasets have been shown to underestimate emissions from some of these processes \parencite{Alvarez.RA.2018_AssessmentMethaneEmissions, Bakkaloglu.S.2022_MethaneEmissionsBiomethane}.
It would therefore be valuable for energy system models to allow technology performance to be adjusted using empirical emission estimates without adversely affecting the validity of other techno-economic parameters.

Finally, the third challenge is that energy models tracking emissions of multiple gases should still comply with basic stoichiometry and thermodynamic laws.
Leakage of \ce{CH4} makes both the energy embedded in the gas and its carbon atom unavailable for processes further down the supply chain, meaning modellers should be careful not to double count it in emission budgets.
Ideally, they should also account for the efficiency penalties inherent in systems with higher leakages.
This increases in importance when technologies like bioenergy with carbon capture and storage (BECCS) are under consideration, as improper formulations may mis-state the carbon neutrality of the system \parencite{EleanorTanzer.S.2019_WhenAreNegative}.

\subsubsection{Required updates to core mathematical formulation to represent short-lived pollutants}

Here, we present a simplified power system case where technologies have a single input and output energy carrier, except for power plants that include post-combustion carbon capture (CC), which have an additional \ce{CO2} output stream.
To achieve this, we will extend Calliope's base mathematics.
For brevity, we summarise all additional \textbf{parameters} in \Cref{tab:leak-params}.

\begin{table}[hbt]
\centering
\caption{
Parameters added to Calliope's base mathematics to account for SLCP effects.
`NaN' refers to the default being empty, or Not a Number.
Their definition in Calliope YAML can be found in the supplementary material (\Cref*{sec:slcp-parameters}).
}
\label{tab:leak-params}
\begin{tabularx}{\linewidth}{@{}ll>{\raggedright\arraybackslash}X@{}}
\toprule
Parameter          & Default & Description                                                          \\ \midrule
\code{leak_in}           & 0       & Observed leakage, as a share of a consumed carrier.                   \\
\code{leak_out}          & 0       & Observed leakage, per unit of a produced carrier.                     \\
\code{leak_in_ref}      & 0       & Reference leakage, as a share of a consumed carrier.                  \\
\code{leak_out_ref}     & 0       & Reference leakage, per unit of a produced carrier.                    \\
\code{mass_per_energy}  & 0       & Mass per energy for an emitted gas.                                   \\
\code{co2_per_mass}     & 0       & Carbon in an emitted gas, as \ce{CO2} mass per mass.                  \\
\code{co2_intensity}     & 0       & \ce{CO2} intensity of a carrier, as \ce{CO2} mass per energy.         \\
\code{cc_rate}           & NaN    & Post-combustion capture rate of power plants.                         \\
\code{cc_heat_per_co2} & 0       & Heat per unit of captured \ce{CO2}.                                   \\
\code{cc_boiler_eff}    & NaN    & Boiler efficiency in a carbon capture unit.                           \\
\code{cc_elec_per_co2} & 0       & Electricity per unit of captured \ce{CO2}.                            \\
\code{gwp}                & 0       & GWP of an emitted gas at a chosen horizon.                            \\
\code{ghg_cap}           & NaN    & System-wide annual GHG budget.                                        \\ \bottomrule
\end{tabularx}
\end{table}

\paragraph{Post-combustion carbon capture.}
Firstly, to derive the energy requirements of these units we define \textbf{global expressions} based on a few technical parameters \parencite{Millinger.M.2025_DiversityBiomassUsage}.
As shown in \Cref{lst:cc_expressions}, parasitic fuel loss is derived from heat requirements per captured \ce{CO2} mass combined a boiler efficiency (\code{cc_boiler_fuel}), and a similar expression is used to penalise the plant's electrical output (\code{cc_elec_use}).
Both expressions are tied to an additional power plant output for the captured \ce{CO2} (\code{flow_out[carriers=carbon_dioxide]}), enabling the model to scale these losses with the operational set point.

\begin{listing}[!h]
  \begin{yamlcode}
global_expressions:
  cc_boiler_fuel:
    description: Fuel burnt internally to raise capture steam.
    unit: energy
    default: 0
    order: -4
    foreach: [nodes, techs, carriers, timesteps]
    where: cc_rate AND cc_boiler_eff AND carrier_in
    equations:
      - expression: >-
          cc_heat_per_co2 / cc_boiler_eff
          * flow_out[carriers=carbon_dioxide]
  cc_elec_use:
    description: CC electricity penalty.
    unit: energy
    default: 0
    order: -4
    foreach: [nodes, techs, carriers, timesteps]
    where: cc_rate AND cc_elec_per_co2 AND carriers==electricity
    equations:
      - expression: >-
          cc_elec_per_co2 * flow_out[carriers=carbon_dioxide]
  \end{yamlcode}
  \caption{
  Global expressions used to automatically derive energy requirements of post-combustion carbon capture units.
  \code{order:} is used to execute these expressions before other expressions that need these values.
  Equivalent mathematical expressions can be found in \Cref*{eq:cc_boiler_eff,eq:cc_elec_use}.
  }
  \label{lst:cc_expressions}
\end{listing}

The constraints of the model must also be modified to account for these energy penalties (see \Cref{lst:cc_constraints}).
This involves altering Calliope's default constraint for the maximum output of technologies (\code{flow_out_max}) to account for the electrical loss of CC units,
and the addition of a new balance constraint (\code{cc_balance}) used to scale the stream of captured \code{CO2} to the chosen carbon capture rate (\code{cc_rate}).
Notably, the latter constraint has no need to define conditionals regarding \code{cc_elec_use} since its default value is 0, leaving non-CC technologies unaffected.
Additionally, Calliope's default energy balance constraint (\code{balance_conversion}) is adjusted with a special \code{where} case for the carrier outflow of captured \ce{CO2}, which cannot contribute energy and is in a different physical basis (i.e., mass instead of energy).

\begin{listing}[!h]
  \begin{yamlcode}
constraints:
  flow_out_max:
    description: >-
      Set the upper bound of a technology's outflow.
    foreach: [nodes, techs, carriers, timesteps]
    where: carrier_out
    equations:
      - expression: >-
          flow_out + cc_elec_use <= flow_cap * timestep_resolution
  cc_balance:
    description: Captured and vented CO2 split
    foreach: [nodes, techs, costs, timesteps]
    where: cc_rate AND costs==co2
    equations:
      - expression: >-
          (1 - cc_rate) * flow_out[carriers=carbon_dioxide]
          * co2_intensity[carriers=carbon_dioxide]
          == cc_rate * co2_emitted
  balance_conversion:
    description: >-
      Balances inflow and outflow in conversion technologies
    foreach: [nodes, techs, timesteps]
    where: base_tech==conversion AND NOT include_storage==true
    equations:
      - where: NOT cc_rate
        expression: >-
          sum(flow_out_inc_eff, over=carriers) ==
          sum(flow_in_inc_eff, over=carriers)
      - where: cc_rate
        expression: >-
          flow_out_inc_eff[carriers=electricity] ==
          sum(flow_in_inc_eff, over=carriers)
  \end{yamlcode}
  \caption{
  Constraints related to the operation of carbon capture units in power plants.
  Equivalent mathematical expressions can be found in \Cref*{eq:flow_out_max_cc,eq:cc_balance,eq:balance_conversion}.
  }
  \label{lst:cc_constraints}
\end{listing}

\paragraph{Emission of SLCPs.}
To capture SLCP impacts, we introduce parameters describing the share of input (\code{leak_in}) or output (\code{leak_out}) energy lost to leakage at each facility.
However, technical datasets often report SLCP emissions that are already pre-computed at a reference efficiency \parencite{DEA2026TechCatalogue}.
If this is not handled carefully, modellers risk double-counting the losses already embedded in the reference leakage values (\code{leak_in_ref}, \code{leak_out_ref}), which would bias comparisons across technologies.
To avoid this, we define additional \textbf{global expressions} that allow the model's mathematics to rescale technology performance at either the input (\code{leak_factor_in}) or output (\code{leak_factor_out}) side relative to the reference values provided in technical catalogues.
Using these adjusted leakage factors and the aforementioned carbon capture energy requirements, the inflows (\code{flow_in_inc_eff}) and outflows (\code{flow_out_inc_eff}) of technologies are adjusted to preserve the energy balance constraint of Calliope, as seen in \Cref{lst:lf_expressions}.

\begin{listing}[!h]
  \begin{yamlcode}
global_expressions:
  leak_factor_in:
    description: >-
      Usable share of an input relative to a reference leakage.
    unit: unitless
    default: 1
    order: -4
    foreach: [nodes, techs, carriers]
    where: any(leak_in, over=costs) OR any(leak_in_ref, over=costs)
    equations:
      - expression: >-
          (1 - sum(leak_in, over=costs)) /
          (1 - sum(leak_in_ref, over=costs))
  leak_factor_out:
    description: >-
      Gross production per net output relative to the reference leakage.
    unit: unitless
    default: 1
    order: -4
    foreach: [nodes, techs, carriers]
    where: any(leak_out, over=costs) OR any(leak_out_ref, over=costs)
    equations:
      - expression: >-
          (1 + sum(leak_out, over=costs)) /
          (1 + sum(leak_out_ref, over=costs))
  flow_in_inc_eff:
    equations:
      - where: base_tech==transmission
        expression: >-
          flow_in * flow_in_eff * flow_in_eff_per_distance ** distance
      - where: NOT base_tech==transmission
        expression: >-
          (flow_in - cc_boiler_fuel) * flow_in_eff * leak_factor_in
  flow_out_inc_eff:
    equations:
      - where: base_tech==transmission
        expression: >-
          flow_out / (flow_out_eff*flow_out_eff_per_distance**distance)
      - where: NOT base_tech==transmission
        expression: >-
          (flow_out + cc_elec_use) / flow_out_eff * leak_factor_out
  \end{yamlcode}
  \caption{
  Global expressions related to the adjustment of technology efficiency relative to empirical and reference leakage factors at either the input or output side of a facility, also accounting for the energy penalties of carbon capture units.
  Equivalent mathematical expressions can be found in \Cref*{eq:leak_factor_in,eq:leak_factor_out,eq:flow_in_inc_eff,eq:flow_out_inc_eff}.
  }
  \label{lst:lf_expressions}
\end{listing}

\paragraph{Carbon stoichiometry.}
To allow Calliope to endogenously trace the impacts of emitted gases, \textbf{global expressions} are added to calculate the mass of these emitted gases and the \ce{CO2} content embedded within them (see \Cref{lst:stoichiometry}).
First, \code{cost_leakage} converts the energy embedded in the previously mentioned \code{leak_in} and \code{leak_out} parameters into an emissions ``cost'' (\code{cost_leakage}) for the relevant SLCP.
For simplicity, we assume that the fuel consumed for carbon capture heat does not contribute to these emissions, so it is subtracted from the input.
Second, these masses are converted into an equivalent \ce{CO2} mass (\code{leaked_carbon}) using their molecular weight (e.g., 44/12 for \ce{CH4}, or 0/12 for \ce{H2}, as it has no carbon atom).
Finally, the \ce{CO2} emissions of each technology (\code{co2_emitted}) are calculated dynamically as the difference between the carbon content of consumed inputs and the carbon contained in output products and leakages, which ensures carbon stoichiometry.
As a result, biofuel technologies appear carbon-positive, which can be cancelled out via a biofuel supply that takes \ce{CO2} from the atmosphere to produce biofuel feedstocks, closing the carbon balance.

\begin{listing}[!h]
  \begin{yamlcode}
global_expressions:
  cost_leakage:
    description: Mass of gases leaked by technologies
    unit: mass
    default: 0
    order: -3
    foreach: [nodes, techs, costs, timesteps]
    where: >-
      base_tech==conversion
      AND (any(leak_in, over=carriers) OR any(leak_out, over=carriers))
    equations:
      - expression: >-
          mass_per_energy * (
            sum(leak_in * (flow_in - cc_boiler_fuel), over=carriers)
            + sum(leak_out * flow_out, over=carriers)
          )
  leaked_carbon:
    description: Carbon in the gases leaked, in CO2 mass.
    unit: mass
    default: 0
    order: -2
    foreach: [nodes, techs, timesteps]
    where: base_tech==conversion
    equations:
      - expression: >-
          sum(cost_leakage * co2_per_mass, over=costs)
  co2_emitted:
    description: CO2 vented (inflowing - outflowing - leak carbon)
    unit: mass
    default: 0
    order: -1
    foreach: [nodes, techs, costs, timesteps]
    where: base_tech==conversion AND costs==co2
    equations:
      - expression: >-
          sum(co2_intensity * flow_in, over=carriers)
          - sum(co2_intensity * flow_out, over=carriers)
          - leaked_carbon
  \end{yamlcode}
  \caption{
  Global expressions and constraints to ensure stoichiometric balance of carbon between leaks, fuels, and vented/captured \ce{CO2}.
  An equivalent mathematical expression can be found in \Cref*{eq:cost_leakage,eq:leaked_carbon,eq:co2_emitted}.
  }
  \label{lst:stoichiometry}
\end{listing}

\paragraph{GWP horizons.}

Lastly, we enable the model to penalise emissions by expanding Calliope's pre-existing expression for variable operational costs (\code{cost_operation_variable}) with our expressions for \ce{CO2} emissions (\code{co2_emitted}) and SLCP leakage (\code{cost_leakage}).
When combined with a new GHG emissions constraint (\code{ghg_cost_max}), this allows modellers to penalise technologies according to GWP values at the horizon of their choice, for any combination of emitted gases.
For example, one could count only \ce{CO2} emissions (\code{gwp={"co2": 1}}), or additionally penalise \ce{CH4} emissions at a 20 year horizon (\code{gwp={"co2": 1, "ch4": 81}}).
\Cref{lst:gwp} showcases these additions.

\begin{listing}[!h]
  \begin{yamlcode}
global_expressions:
  cost_operation_variable:
    description: Operating costs per timestep of technologies.
    unit: cost/hour
    default: 0
    equations:
    - expression: >- 
        timestep_weights * ($cost_export + $cost_flow_out +
        $cost_flow_in + cost_leakage + co2_emitted)
    sub_expressions:
      cost_export:
      - expression: sum(cost_export * flow_export, over=carriers)
      cost_flow_in:
      - where: base_tech==supply
        expression: cost_source_use * source_use
      - where: NOT base_tech==supply
        expression: sum(cost_flow_in * flow_in, over=carriers)
      cost_flow_out:
      - expression: sum(cost_flow_out * flow_out, over=carriers)
    foreach: [nodes, techs, costs, timesteps]
    where: >- 
      cost_export OR cost_flow_in OR cost_flow_out OR
      cost_source_use OR cost_leakage OR co2_emitted
constraints:
  ghg_cost_max:
    description: Bound the GWP weighted sum of emissions per gas.
    where: ghg_cap
    equations:
      - expression: sum(cost * gwp, over=[nodes, techs, costs]) <= ghg_cap
  \end{yamlcode}
  \caption{
  Global expressions and constraints to ensure stoichiometric balance of carbon between leaks, fuels, and vented/captured \ce{CO2}.
  An equivalent mathematical expression can be found.
  }
  \label{lst:gwp}
\end{listing}

\subsubsection{Showcasing short-lived pollutant tracking}

To showcase our customised formulation, in which we account for carbon capture technologies and the leakage of gases, while respecting carbon stoichiometry at each technology's boundary, we solved a trivial biogas-to-power supply chain problem.
These technologies include, in order, a: raw biogas feedstock supply, biogas processing facility, biogas upgrading unit, and electrical gas engine power plant (with or without carbon capture).
We defined the supply chain in a minimal Calliope model with one node, with all technologies connected in sequence up to the power plant.
We then varied two system attributes, for a total of four cases: whether or not the gas engine was equipped with a CC unit with a carbon capture rate of 90\%, and whether the leakage factor parameters came from technical references (Ref.) or from scientific literature (Lit.).
The Ref. cases used the leakage factors featured in the technological specifications published by the Danish Energy Agency \parencite{DEA2026TechCatalogue}, assuming zero where no reference value was provided.
The Lit. cases used factors derived from from field measurements of biogas \parencite{Bakkaloglu.S.2022_MethaneEmissionsBiomethane,Wechselberger.V.2023_MethaneLossesDifferent} and gas engine \parencite{Breon.FM.2026_UnexpectedSourceMethane} infrastructure.
All results shown are expressed relative to the biogas feedstock to enable comparisons between the two power plant choices.

Regarding emissions, we obtained GWP values at horizons of 100 years and 20 years from the work of \textcite{Ocko.IB.2022_ClimateConsequencesHydrogen, Duan.L.2023_CommentClimateConsequences} for \ce{CH4} (29.25 and 81.83, respectively).
These GWPs include the warming caused by the \ce{CO2} formed when \ce{CH4} oxidises in the atmosphere, because our model counts the carbon in leaked \ce{CH4} separately from \ce{CO2} emissions while crediting the carbon in the biogas feedstock as a negative \ce{CO2} emission.
If oxidation was not considered, the carbon in emitted \ce{CH4} would not decay into \ce{CO2} and the carbon balance would not be closed.
Lastly, we assume that biogas contains 65\% \ce{CH4} by volume, with the rest being \ce{CO2}.

\begin{figure}
    \centering
    \includegraphics[width=1\linewidth]{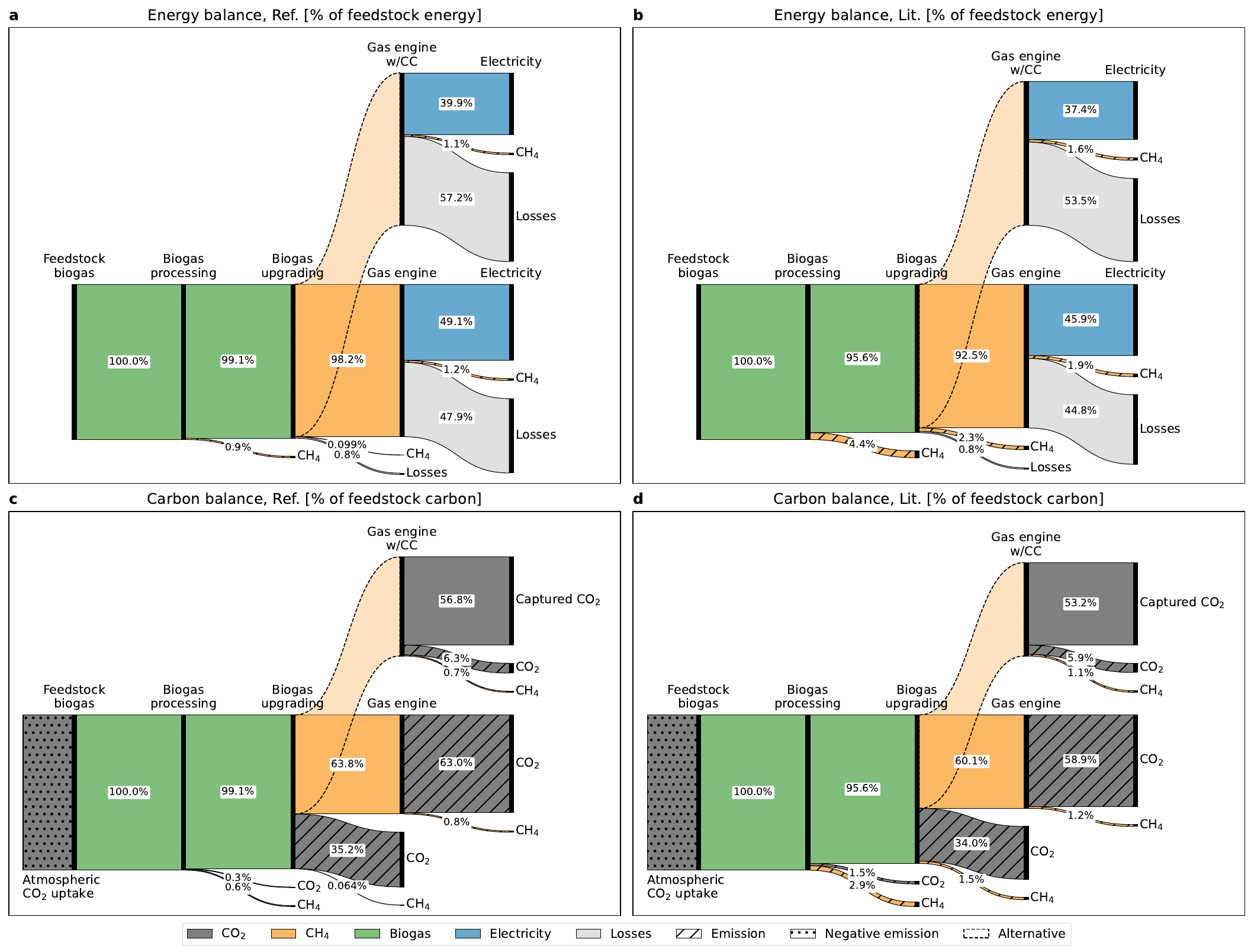}
    \caption{
    Tracking of energy losses and emissions across the supply chain of biogas-to-power technologies in a Calliope model with customised carbon stoichiometry mathematics, using supplied feedstock as the basis.
    Two cases are shown: one using leakage factors as specified in reference datasets (Ref., left) and one using factors obtained from field measurements or lab experiments (Lit., right).
    Each case also includes a gas engine powerplant with and without carbon capture (CC) for comparison.
    \textbf{a-b} Energy balance at each technology boundary, in \% of feedstock energy lost.
    \textbf{c-d} Carbon stoichiometry at each technology boundary, in \% of feedstock carbon lost.
    }
    \label{fig:biogas_sankey}
\end{figure}

\Cref{fig:biogas_sankey} shows the results per technology, confirming that the model correctly adjusts its energy and carbon balances when either CC units are added or when leakage factors deviate from the reference.
Contrasting \Cref{fig:biogas_sankey}a-b helps us assess how the formulae penalises the supply chain when either higher leakage or carbon capture units are present; this is easiest to see for the gas engine power plant as it is the only technology whose electrical output can be penalised by both (\Cref{fig:biogas_sankey}b, top).
Of the two, the CC unit dominates, reducing useful electrical output by -9.2\% (Ref.) and -8.5\% (Lit.), compared with -3.2\% and -2.5\% for the Lit. leakage factors (with and without CC, respectively).
\Cref{fig:biogas_sankey}c-d demonstrate how the model keeps the carbon flowing across the chain stoichiometrically balanced: all carbon taken from the atmosphere to produce feedstock is either re-emitted as \ce{CO2} or \ce{CH4}, or sequestered underground, with none left unaccounted for.
In both cases the CC case has a net removal of 56.8\% to 53.2\% of the atmospheric carbon, and an overall leakage of \ce{CH4} between 1.364\% to 5.5\% emissions, which is within the range observed in meta-studies \parencite{Bakkaloglu.S.2022_MethaneEmissionsBiomethane, Olczak.M.2026_MajorityMethaneEmissions}.

\begin{figure}
    \centering
    \includegraphics[width=1\linewidth]{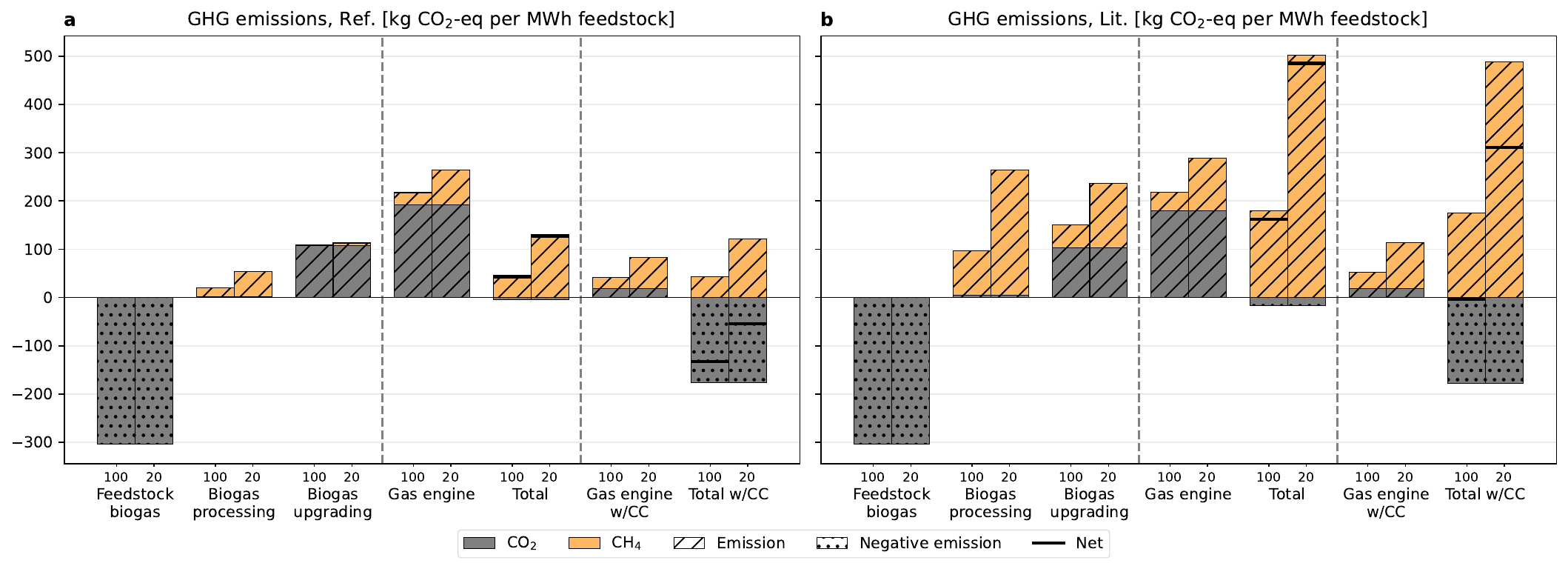}
    \caption{
    Emissions per stage in the supply chain of biogas-to-power technologies in \kgeqfeed.
    Values are derived per technology using a GWP of 100 years (29.25) and 20 years (81.83) for \ce{CH4} emissions.
    Cases are subdivided by whether or not a CC unit was present in the power plant (grey vertical bars), including the compounded total effect.
    \textbf{a} Emissions per stage using leakage rates seen in reference datasets (Ref.).
    \textbf{b} Emissions per stage using leakage rates obtained in field studies or lab experiments (Lit.).
    }
    \label{fig:biogas_ghg}
\end{figure}

\Cref{fig:biogas_ghg} shows the estimated impact of the biogas supply-chain at various configurations of the emission constraint (\Cref{lst:gwp}).
In particular, the importance of accounting for SLCP emissions is easily demonstrated by the scenarios without CC, which are both slightly net-negative at -4 and -17 \kgeqfeed (Ref. and Lit., respectively) when \ce{CH4} emissions are ignored, explained by the missing carbon atoms in the emitted \ce{CH4}.
When \ce{CH4} is accounted using GWP100, these cases become net-positive at 42 and 163 \kgeqfeed, elucidating the concerns raised by \textcite{Grubert.E.2020_ScaleRenewableNatural}.
Our model is also able to show how the net-benefit of \ce{CH4} supply-chains is particularly sensitive to the interaction of SLCP leakage factors and the choice of GWP horizon.
In the most optimistic case (Ref. and CC), switching from GWP100 to GWP20 diminishes net benefits by 59\% (-133 to -55 \kgeqfeed), and if field measurements are used instead (Lit. and CC), the system toggles between barely net-negative to net-positive (-4 to +311 \kgeqfeed).

\subsection{Investment pathways}
\label{sec:case_study_2}

Decarbonising an energy system is not only a matter of what configuration we want to reach in the future but also of how to actually reach it. 
In recent years, energy system modelling has increasingly focused on system evolution, moving beyond the optimal design of only the target-year configuration, using overnight optimisation \parencite{RuizManuel2026}, as it can be highly sensitive to techno-economic assumptions and projections \parencite{Neumann2023}. 
Furthermore, an optimal target-year energy system does not necessarily imply an optimal transition pathway \parencite{Prinsloo2026}.
It neglects the temporal sequence of investments and decommissioning decisions that might constrain successive technological choices and affect the overall cost and feasibility of the transition itself \parencite{Loffler2019, Mannhardt2026}. 
Moreover, the explicit representation of transition pathways provides a methodological basis for adaptive planning approaches, where investments can be progressively adjusted as new information becomes available \parencite{Iseri2026}.

Calliope was built to represent energy systems at high spatial and temporal resolution \parencite{pfenninger.pickering_calliope_2018}.
To achieve computational tractability at high resolution, it relies on an overnight optimisation approach. 
In this second case study, we illustrate how its native formulation can be easily extended to represent multi-period investment planning under perfect foresight, in which the model has full knowledge of future system conditions throughout the planning horizon. 
We then compare the effect of necessary time dimension simplifications to ensure computational tractability on model accuracy, showcasing the benefit of separating data and mathematics; the extended mathematical formulation need not change as we investigate different input data formulations. 

\subsubsection{Extending model dimensions}

To move beyond Calliope's native overnight optimisation approach, we propose a mathematical formulation that decouples three temporal layers, each one defining a dimension in the optimisation problem:

\begin{enumerate}
    \item Investment decisions (dimension: \code{decision_years}), defining the milestone (or decision) years within the planning horizon in which new investments can be decided;
    \item Asset state (dimension: \code{years}, tracking how existing capacity and new investment decision translate into available capacity in each year of the planning horizon;
    \item System operation (dimension: \code{timesteps}), governing dispatch and energy balance through Calliope's native equations.
\end{enumerate}

\begin{figure}
    \centering
    \includegraphics[width=1\linewidth]{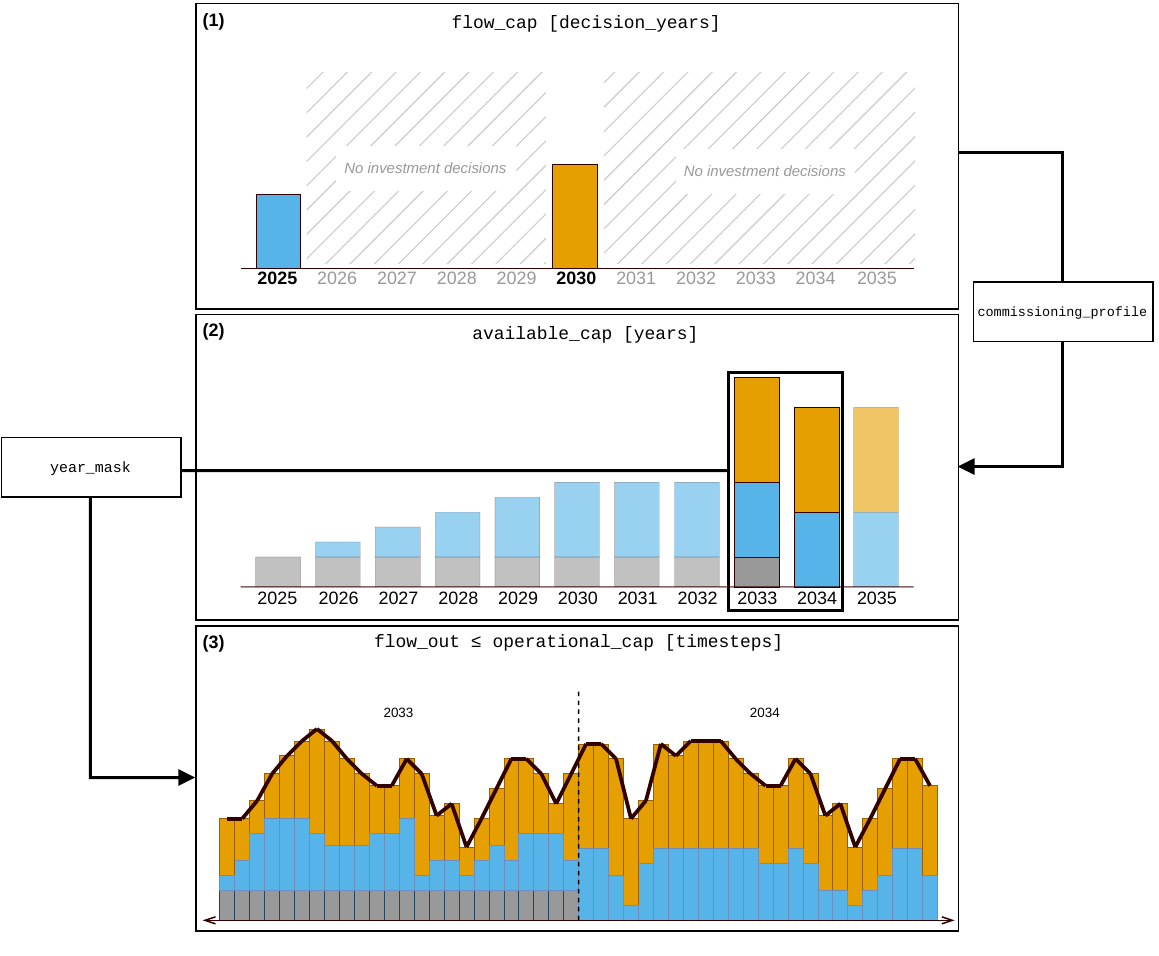}
    \caption{Visual representation of the ``capacity chain" in the proposed multi-period optimisation approach using illustrative years: (1) new capacity can only be decided in the decision years 2025 (blue) and 2030 (orange); (2) new capacity becomes available according to its commissioning profile (progressively for blue and stepwise after a three year delay for orange), while the existing capacity (grey) expires in the end of 2033; (3) finally, the available capacity in each year (highlighted: 2033-2034) is mapped onto the corresponding timesteps as operational capacity, which bounds the dispatch (stacked bars) required to meet the demand (black line).} 
    \label{fig:capacity-chain}
\end{figure}

In Calliope's native overnight optimisation approach, \code{flow_cap} (i.e., nominal capacity) serves a dual purpose, since it represents both the capacity determined by investment decisions and the capacity available for operation within the same modelled year. 
In the proposed approach these roles are decoupled, as new investments can be committed in different milestone years, while available capacity evolves through the planning horizon as assets are commissioned or retired.
Capacity is therefore passed from one temporal layer to the next in three steps (the ``capacity chain"), as shown in \Cref{fig:capacity-chain}. 
First, the dimensions of the native decision variables \code{flow_cap} and \code{purchased_units} (number of discrete units, translated into a continuous capacity value through the parameter \code{flow_cap_per_unit}) are extended, including \code{decision_years}.
Second, the capacity available in each asset state year is determined by combining the residual existing stock with the newly commissioned capacity according to the technology-specific \code{commissioning_profile}, and accounting for exogenous retirements through the boolean parameter \code{forced_retirement_mask}. 
Third, and finally, the boolean lookup \code{year_mask} maps annual capacity onto timesteps. 
Therefore, this term, defined as \code{operational_cap} takes the place of the native \code{flow_cap} in the standard dispatch constraints, as reported in \Cref{lst:multi-period-cap}.

\begin{listing}[!h]
  \begin{yamlcode}
global_expressions:
  available_cap:
    description: >-
        Overall available capacity in each year
    unit: power
    foreach: [nodes, techs, years]
    where: >-
      (base_tech==supply OR base_tech==conversion) 
      AND NOT (asset_type==commodity)
    order: 0
    equations:
      - expression: >-
          forced_retirement_mask * 
          (existing_cap + sum(commissioning_profile * flow_cap, 
          over=[carriers, decision_years]))
  
  operational_cap:
    description: Available capacity mapped from years onto timesteps
    unit: power
    foreach: [nodes, techs, timesteps]
    where: >-
      base_tech==supply 
      OR base_tech==conversion 
      OR base_tech==transmission     
    order: 1
    equations:
      - where: >-
          asset_type == commodity 
          OR base_tech==transmission
      expression: flow_cap_max

      - where: >-
          NOT(asset_type==commodity) 
          AND (base_tech==supply OR base_tech==conversion)
      expression: sum(where(available_cap, year_mask), over=years)

constraints:
  flow_out_max:
    where: >-
      carrier_out AND (base_tech==supply OR base_tech==conversion 
      OR base_tech==transmission)
    equations:
    - expression: >-
          flow_out <= 
          operational_cap * timestep_resolution * flow_out_parasitic_eff                
  \end{yamlcode}
  \caption{
  Main global expressions and constraints to allow multi-period representation of capacity in a single optimisation step. Equivalent mathematical expressions can be found in \Cref*{eq:av_cap,eq:op_cap,eq:flow_out_max_op_cap}.
  }
  \label{lst:multi-period-cap}
\end{listing}

Minimising the equivalent annual cost (Calliope's default objective) may no longer be appropriate when moving from an overnight optimisation to a multi-period one.
It does not capture the costs associated with the transition dynamics, such as when investments are made. 
Minimising the net present cost over the planning horizon does allow us to account for them, and Calliope's flexible formulation allows the objective function to be redefined and customised accordingly, as reported in \Cref*{sec:npc}.

\subsubsection{Exploring alternative temporal resolutions}

Multi-period energy system models commonly restrict investment decisions to milestone years and simplify the treatment of operational dynamics using representative periods (e.g., typical days), to ensure computational tractability \parencite{hunter.etal_modeling_2013}. 
However, the adoption of non-consecutive milestone years introduces additional approximations in the representation of long-term energy system dynamics. 
In common modelling approaches, intermediate years are either not explicitly represented \parencite{kassel.etal_method_2025, RuizManuel2026}, or approximated through constant or linearly interpolated trajectories of capacities and operational variables \parencite{candas.etal_code_2022, RuizManuel2026}. 
Such simplification may distort asset lifetimes, investment timing and estimates of cumulative costs and emissions \parencite{loulou.etal_documentation_2016a, RuizManuel2026}, while leaving system feasibility in intermediate years unverified \parencite{candas.etal_code_2022}.
Similarly, simplified or neglected commissioning lead times may yield overly optimistic transition pathways \parencite{koutsandreas2026horizon}. 

To address these aspects, we can explore different assumptions on temporal resolution without needing to touch the mathematics we have just defined.
Instead, we update the input data tables. 
To undertake this exploration, we use a small test model representing a power system with two interconnected nodes over the period 2025-2035, which we will solve under perfect foresight. 
The system has gradually increasing electricity demand and tightening emissions constraints in two milestone years (i.e., 2030 and 2035). 
It initially relies on natural gas plants of different ages, which progressively expire over the horizon. 
New investments can be made both in dispatchable and variable renewable generation technologies; energy storage is excluded for simplicity. 
New investments are decided only in specific decision years (2025 and 2030), but become available throughout the transition period according to technology-specific commissioning profiles provided to the model as a parameter. 
Notably, new investments modelled as discrete units (e.g., new natural gas plants) follow a stepwise commissioning profile.
Therefore, the entire capacity becomes available after a predefined lead time following the investment decision.
For distributed technologies (e.g., solar photovoltaics), which are modelled as single units with continuous capacities, a progressive commissioning profile is used; fractions of committed capacity can then become available over successive years. 

\begin{figure}
    \centering
    \includegraphics[width=1\linewidth]{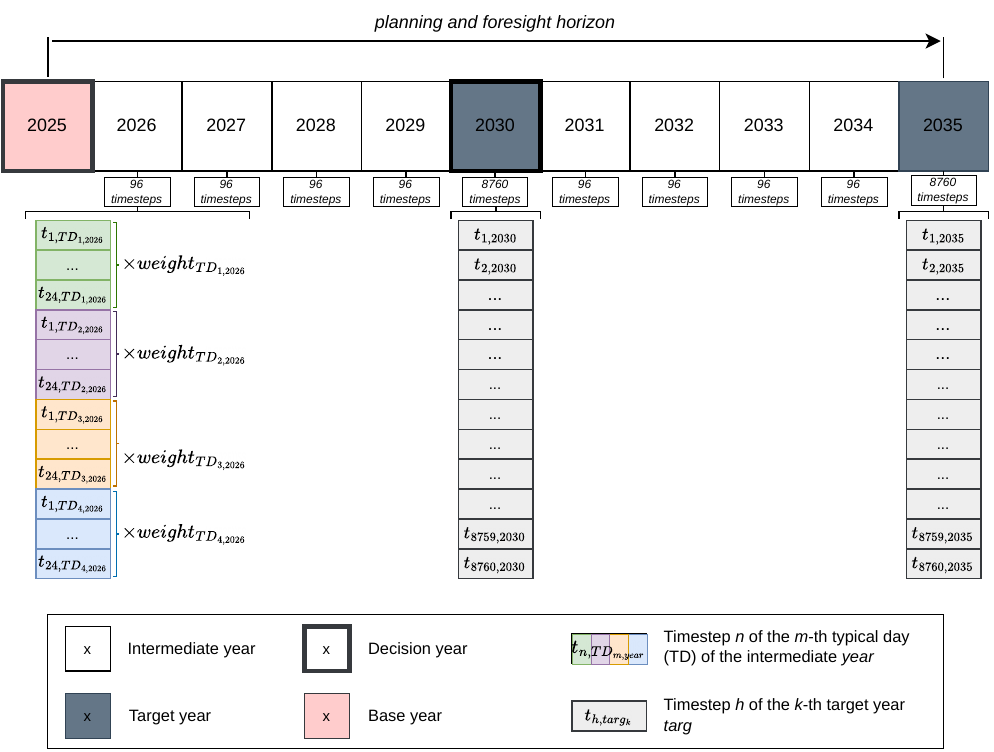}
    \caption{Hybrid temporal resolution in the proposed approach for multi-period optimisation under perfect foresight.}
    \label{fig:temporal-res}
\end{figure}

We explored how different temporal resolutions over the modelled horizon behave with respect to a benchmark case, which is resolved with full hourly resolution across all ten years, ignoring leap days (87,600 timesteps). 
We tested five different cases:

\begin{enumerate}
    \item 4 typical days: 4 typical days (TD) per year;
    \item 4 typical days + extremes: 4 TD plus 2 extreme days corresponding to the highest peak demand and residual demand conditions per year;
    \item Hybrid 2030, 2035: 4 TD per year for intermediate years (2026-2029 and 2031-2034) and full hourly resolution for target years (represented in \Cref{fig:temporal-res} as an example);
    \item Hybrid 2030, 2035 + extremes: 4 TD plus 2 extreme days per year for intermediate years and full hourly resolution for target years;
    \item Hybrid 2030, 2033, 2035: 4 typical days for intermediate years and full hourly resolution for 2030, 2033 and 2035.
\end{enumerate}

We selected 2033 as a sensitivity case because it coincides with the scheduled retirement of a natural gas plant in the test model. 
This allows us to explore the value of increased temporal resolution in an intermediate non-target year, when investment decisions and technology commissioning may significantly affect the transition towards the 2035 emission target. 

\begin{figure}
    \centering
    \includegraphics[width=1\linewidth]{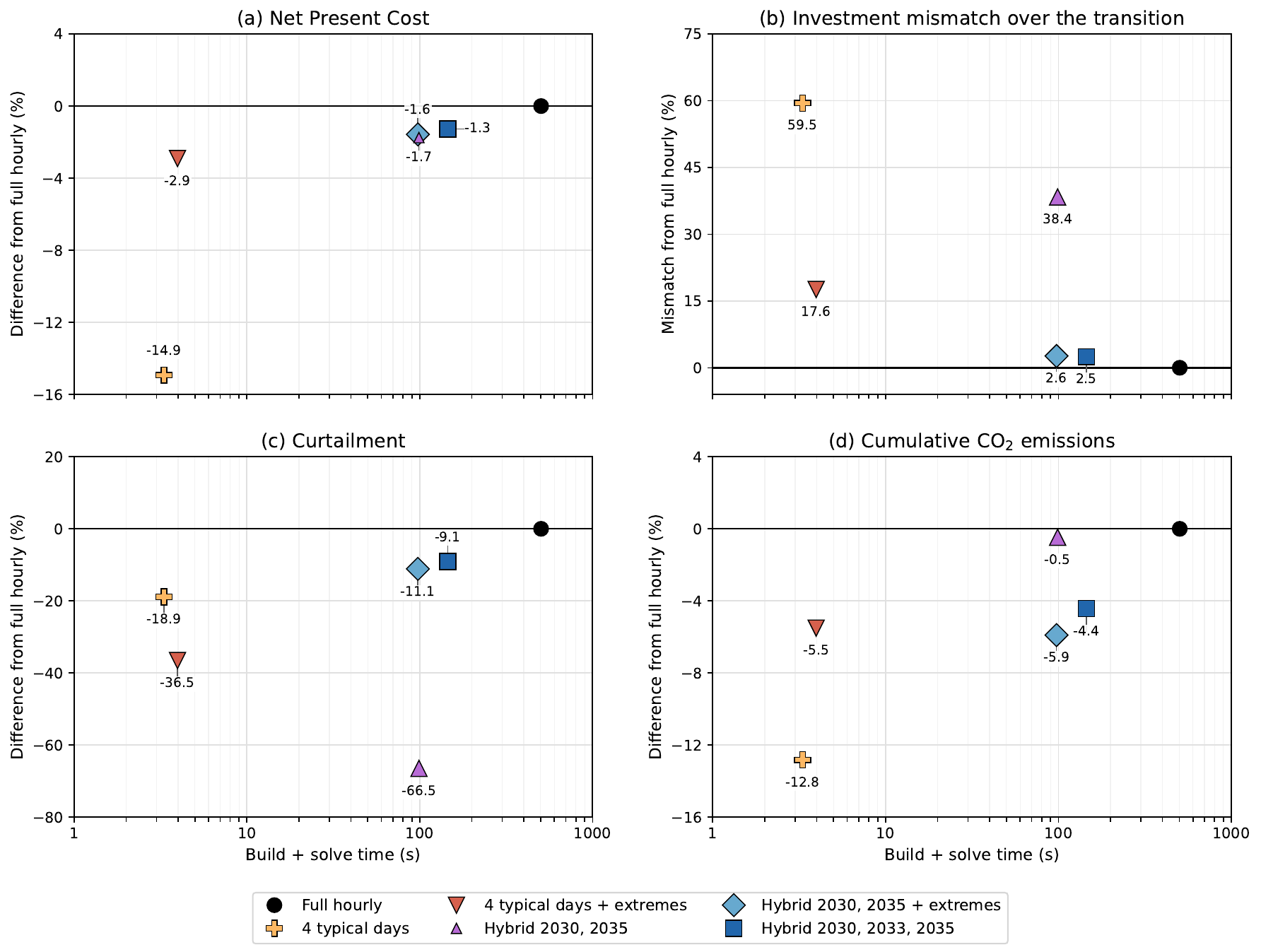}
    \caption{Accuracy of reduced temporal resolutions against computational time, relative to the full-hourly model (zero line). 
    (a) Net present cost, (c) curtailment and (d) cumulative \ce{CO2} emissions are relative differences from the full-hourly model. 
    (b) Investment mismatch is the sum of absolute differences in new capacity by region, technology and decision year, relative to the full-hourly total. 
    Time is build plus solve time of a single run.
    Y-axis values are given also as labels on each marker.}
    \label{fig:pathway-accuracy}
\end{figure}

The results of the test runs show that retaining hourly resolution in the policy-binding years while representing intermediate years with typical and extreme days closely reproduces the investment decisions of the fully hourly model: capacity deviation is just 2.6\%, compared with 17.6\% when using typical and extreme days alone. 
This hybrid formulation also improves the representation of dispatch and curtailment, at about one fifth of the computational time for the fully hourly formulation. 
Notably, the hybrid configuration without extreme days performs worse than the configuration with four typical days and extreme days, both in investment mismatch (38.4\% vs 17.6\%) and curtailment deviation (-66.5\% vs -36.5\%), despite retaining hourly resolution in two years. 
This result can be interpreted in light of our perfect foresight assumption. 
Since 2030 is the final decision year, investment choices are influenced by operating conditions throughout the remainder of the planning horizon. 
In the absence of extreme days, temporal aggregation may smooth out critical demand and renewable availability conditions in intermediate years, making their adequacy requirements less stringent in the model. 
Consequently, investment decisions appear to be primarily driven by requirements of 2035, which retains full hourly resolution and is subject to the final emission target. 
In particular, the model decides to invest in a firm, carbon-free technology with a four-year lead time, which is therefore unavailable in 2033, when a substantial share of existing generation capacity is retired. 
This highlights once more how temporal aggregation may hide intermediate adequacy requirements, particularly when investment lead times and capacity retirements are explicitly modelled. 

\begin{figure}
    \centering
    \includegraphics[width=1\linewidth]{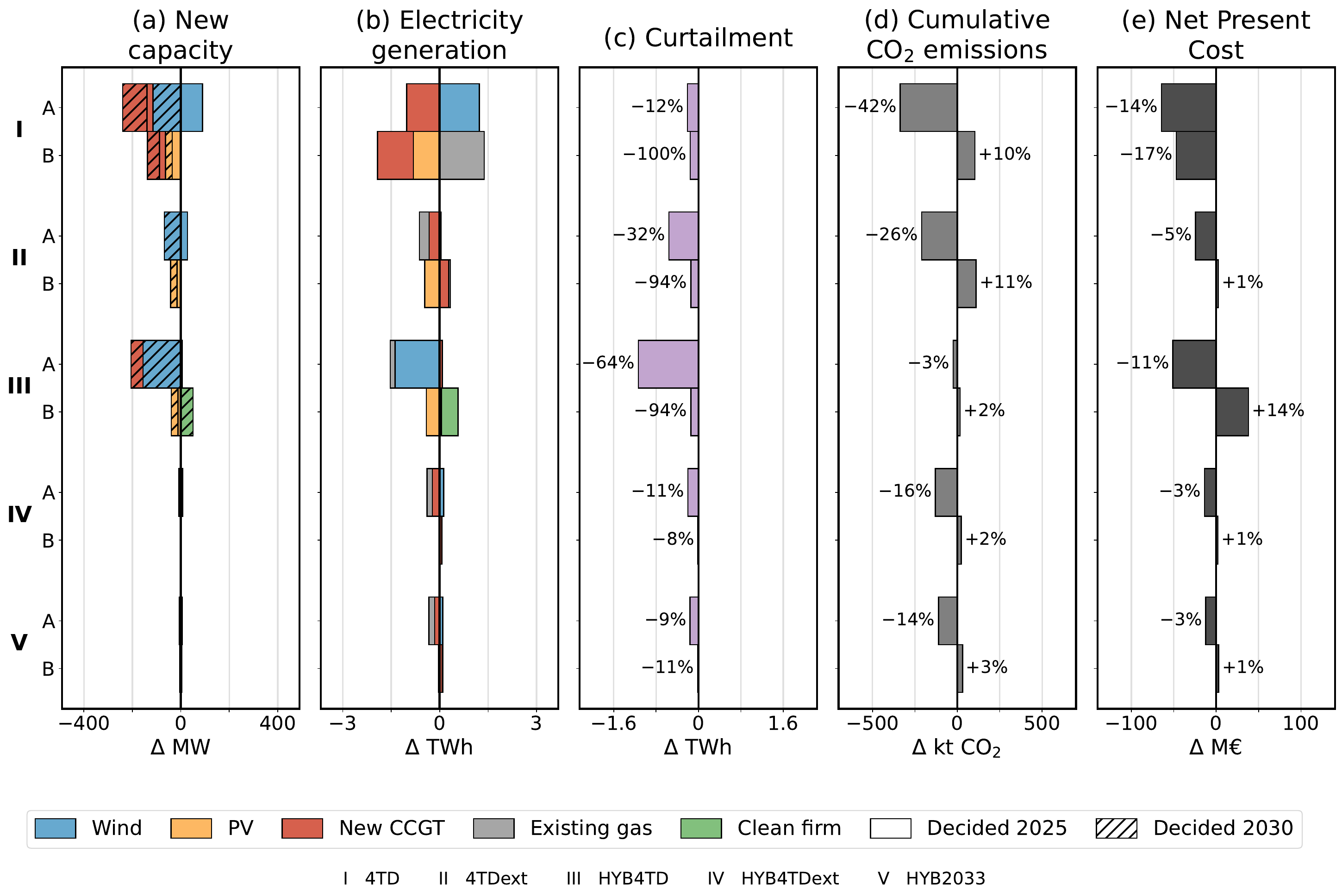}
    \caption{Regional differences from the full-hourly model for each reduced temporal resolution: (I) 4 typical days; (II) 4 typical days + extremes; (III) hybrid with full-hourly years 2030 and 2035; (IV) as III, plus extremes; (V) hybrid with full-hourly years 2030, 2033, and 2035. 
    A and B denote the two regions.
    Sub-plots represent: (a) Additional capacity of the investable technologies (wind, photovoltaics, new natural gas, and clean firm) built at each investment decision, in MW; (b) Electricity generated by each technology, summed over all modelled years, in TWh; (c) Curtailed electricity, i.e., generation in excess of demand after exchange with the other region; (d) CO$_2$ emissions summed over all modelled years, in kt; and (e) Net Present Cost of the regional system, in M€. In panels (c)-(e), the label next to each bar gives the difference as a percentage of full-hourly value for the same region.}
    \label{fig:regional-breakdown}
\end{figure}

At system level, typical days with extreme days may seem a reasonable compromise: net present cost within 3\% and cumulative emissions within 6\% of the full-hourly model, at a few seconds of computational cost. 
However, looking at the regional breakdown in \Cref{fig:regional-breakdown}, we can see that this agreement comes from compensating errors.
Region B installs about 40\% less solar photovoltaics, almost entirely misses its curtailment (-94\%), and its emissions are overestimated (+11\%), while those of region A are underestimated (-26\%). 
The hybrid formulation with extreme days reduces these deviations considerably. 
In cases in which regional investment and operation matter, the additional computational effort might be therefore justified. 
Also, since typical-day aggregation may underestimate inter-day variability and smooth out extreme operating conditions, the advantage of keeping selected years at hourly resolution is expected to grow in systems with substantial storage capacity, particularly for long-duration storage. 
This will be explored in future work.

\section{Discussion and conclusion}
\label{sec:discussion}

Separating the mathematical formulation from the code that implements it and the data it uses addresses an obstacle to the transparency of energy system models that is rarely acknowledged. 
Calls for openness in energy modelling have focussed too long on only the publication of the code and data, but access to the source code does not by itself make a model's mathematical formulation accessible or extensible.
Indeed, the mathematics is often distributed across code that also handles data processing and solver interfacing.
Identifying the full extent of model parameters, limits on what can be used in a given mathematical formulation, and how statistics are generated in post-processing can be insurmountable.
This is exacerbated by extensions to model mathematics and post-processing being undertaken in study-specific scripting as the approach taken by a study's modelling team may differ considerably from that of the base framework, further obfuscating the mathematics.
This creates a barrier to building on others' work, perhaps the reason why there are now over 200 open-source energy system modelling frameworks \parencite[]{openmod_tracker}, all implementing roughly the same mathematics.
Expressing the mathematics in a structured, human-readable text file -- with a focus on natural language definitions, comprehensive problem definition from input metadata through to post-processing, and implicit handling of dimension broadcasting -- makes the formulation a distinct data object that can be inspected, validated, versioned, and extended independently of a modelling framework's overall implementation.
The case studies presented in this paper show how self-contained mathematical extensions can rapidly be developed on top of Calliope's base mathematics without touching the framework's source code, how post-processing expressions can be used to communicate key insights, and how models can be documented as typeset mathematics directly from the YAML definition effortlessly.
This last point removes a common source of discrepancy between model documentation and model behaviour that existing documentation generators address only partially, since they are limited to the constructs they can parse.
For instance, the Pyomo documentation generator cannot typeset the logic that determines which constraints are built, only the set of dimension members following application of that logic.
In contrast, the declarative representation in Calliope v0.7 includes this as part of the formulation itself so it can be typeset successfully.

These same properties of a declarative mathematical formulation make Calliope well suited to creating and editing with large language models (LLMs).
In most energy modelling frameworks, the formulation is embedded in imperative code, which, for example, specifies the sequence of steps by which constraints are constructed rather than the constraints themselves. 
Modifying such a formulation with an LLM requires it to locate the relevant logic amongst code for data processing, validation, and solver interfacing.
Furthermore, once a change has been made, its effect can often only be verified by building the model in full.
A declarative specification instead presents the formulation directly. There is evidence from other domains that this is a form LLMs handle more accurately than equivalent imperative programs \parencite{Ye2023}.
Additionally, a declarative formulation can be checked without executing it.
In Calliope 0.7, a change can be validated against the schema and parsed to identify malformed expressions, references to undefined components, and dimension mismatches, all without loading data or invoking a solver. 
This enables fast feedback for LLMs to make modifications against.
Ultimately, any mathematical formulation created in this way will require human review.
A constraint with an incorrect sign or inconsistent units will pass these validation checks, so domain expertise is still necessary to confirm the correctness of a given formulation.
This process of manual consistency-checking by domain experts is also made easier with our YAML mathematics however, since the domain expert only needs to understand the mathematical formulation -- which we have designed to be as concise as possible while remaining readable -- rather than a more complex general-purpose programming language.

The syntax and features we present in this paper still have scope for improvement.
In fact, since publishing Calliope 0.7, a separate, cross-framework initiative has been initiated to generalise it for use with other modelling tools.
\code{mathspec} (\url{https://mathspec.readthedocs.io/}) takes its shape and guiding principles from the Calliope 0.7 implementation, and has extended it to include more extensive validation of the defined mathematics.
For instance, the formulation type (linear, mixed-integer, quadratic) can be read from the equations, a wider range of invalid uses of variables is caught (e.g., a product of two sums, a product of three variables, variables in a divisor), and conditions can be reused (a.k.a. `where` strings).
It also improves how extensions and variants of the mathematics, given as separate YAML files, are combined; it enables merging and extending expressions, and renaming entries.
\code{mathspec} is still under active development but is planned to be the package that defines and parses mathematical formulations in Calliope, PyPSA, and fluxopt (a successor of flixOpt, \cite{panitz2022software}, adapted specifically to leverage \code{mathspec}) in their respective next major releases.
Other open-source projects have also, independently, designed similar declarative approaches to Calliope 0.7 and \code{mathspec}.
The GEMS modelling language developed by RTE, for instance, parses similar mathematical expression strings in the relevant sections of the modelling framework's wider YAML syntax \parencite[]{bittar2026gems}.
This hope that more will yet join this ecosystem of tools to further iterate and improve on the work that we have started.

Although what we present here, and has since been developed further in \code{mathspec}, increases transparency and interpretability of the mathematics, it is not a panacea.
Inevitably, a full mathematical definition of a complex optimisation problem will require expertise to understand.
The overall definition can become very long, leading to a document that is no longer readable in practice.
We attempt to mitigate this in our typeset documentation of the base Calliope mathematics by providing clickable cross-references to the terms used in a mathematical component, and a list of other components in which one is used.
This is not possible within the YAML file, which, although aiming to mirror natural language, does introduce yet another algebraic modelling language to the ecosystem.
This requires users to learn a new language to read and, eventually, extend the mathematics of a Calliope model.
We hope that by maintaining the design goal of user-readability, and greater adoption across frameworks via \code{mathspec}, this effort to learn will be deemed worthwhile by users.
However, there are quirks to the syntax that already may be antithetical to this design goal, and to the complete separation of mathematics from code.
Two such cases are the way in which conditions are layered from the "top level" \code{where} string down to sub-expression \code{where} strings, and the requirement for users to develop additional helper functions in Python if they wish to extend the functionality of the mathematics beyond what we publish.
These have both already been addressed in \code{mathspec} but often with trade-offs on readability elsewhere.
Finally, although we aim to be able to validate the mathematics before the computationally intensive task of building the optimisation problem in memory and sending it to the solver, we acknowledge gaps in that process.
One such gap, which we hope to address in a future release, is verifying that expressions and constraints have the correct units and are dimensionally consistent.
For example, in case study 1 (section \ref{sec:case_study_1}), making a unit error in the factors that convert energy units to the mass of emitted gases would greatly impact the results.
This could feasibly be checked before any data is loaded, by resolving the units and dimensions on either side of the constraints.

In the introduction, we argued that no established open-source framework allows users to add their own study-specific mathematics without having to edit framework source files or write their own scripts in a generic programming language to edit a framework's in-memory maths package model object.
That is, user-supplied mathematics is currently not readable, maintainable, or sufficiently separated from program code.
In fact, model mathematics is often buried deep in the code; this is one reason why reviews have limited themselves to comparing high-level feature claims only.
Here, we presented an approach that retains all the strengths of a domain-specific modelling tool while opening up its maths to inspection, modification, and expansion.
In the first case study, we saw that we can add sophisticated and accurate tracking of short-lived pollution by making use of built-in structures, like cost classes for each gas, combined with custom equations ensuring stoichiometric carbon balances are correctly modelled.
In the second case study, we saw that the temporal detail of a model can easily be extended through adding temporally layered dimensions, with model features such as commissioning and decommissioning at one layer and operational decisions at another layer, all while adding just a thin layer on top of the built-in mathematical formulation. 
Together, these case studies demonstrate the strength and practical relevance of our approach.
The energy system modelling field as a whole is starting to move in this direction now: efforts like GEMS and the further development of our own approach in the \code{mathspec} project will only grow in importance in light of the rise of LLM-aided model creation.
In addition, a shared specification like \code{mathspec} will address the weakness of the mathematics still being tied to a specific tool; in our case: Calliope.
Overall, separating model mathematics from model code not only makes models simpler, it makes their assumptions more visible, and visible assumptions are one of the key ingredients for these models to be trustworthy for decision-making and policy.

\section*{Data availability statement}

The code of Calliope v0.7 is openly available on GitHub: \url{https://github.com/calliope-project/calliope}.
The code, data, and customised YAML mathematics to reproduce our two example case studies are also available on GitHub: \url{https://github.com/calliope-project/calliope_v07_examples}.

\section*{Acknowledgements}

The development of Calliope v0.7 was partly funded by the National Renewable Energy Laboratory (NREL).
We would like to acknowledge Tim Tröndle, Francesco Lombardi, Jann Launer, James Morris, and Stefan Strömer for their contributions and suggestions to the core Calliope code during development of the YAML mathematics we present here.

\section*{Author contributions}

Bryn Pickering: Conceptualization, Methodology, Software, Visualization, Writing - Original Draft, Writing - Review \& Editing.
Ivan Ruiz Manuel: Methodology, Software, Writing - Original Draft, Visualization, Writing - Review \& Editing.
Antonio De Padova: Methodology, Writing - Original Draft, Visualization, Writing - Review \& Editing.
Stefan Pfenninger-Lee: Conceptualization, Methodology, Software, Writing - Original Draft, Writing - Review \& Editing, Supervision, Funding Acquisition.

\section*{AI statement}

Claude was used to assist in searching the literature and to assist in writing some of the code that was used to format the figures.
After using this tool, the authors reviewed and edited the content as necessary and take full responsibility for the content in the published article.
Calliope 0.7 development began in 2022 and only late stage features introduced in 2026 were written with AI assistance.
In all such cases, the AI tool used is acknowledged in relevant commit messages and the contributions underwent our established review process.

\printbibliography

\clearpage
\setcounter{section}{0}\setcounter{figure}{0}
\setcounter{table}{0}\setcounter{equation}{0}
\renewcommand{\thesection}{S\arabic{section}}
\renewcommand{\thefigure}{S\arabic{figure}}
\renewcommand{\thetable}{S\arabic{table}}
\renewcommand{\theequation}{S\arabic{equation}}
\providecommand{\theHsection}{}\renewcommand{\theHsection}{S\arabic{section}}
\providecommand{\theHfigure}{}\renewcommand{\theHfigure}{S\arabic{figure}}
\providecommand{\theHtable}{}\renewcommand{\theHtable}{S\arabic{table}}
\providecommand{\theHequation}{}\renewcommand{\theHequation}{S\arabic{equation}}
\section*{Supplementary information}
\section{Additional YAML mathematics examples}

\subsection{Piecewise constraints}

\begin{listing}[!ht]
  \begin{yamlcode}
variables:
  piecewise_cost_investment:
    description: >-
      Variable to track investment costs 
      that are set by a piecewise curve.
    foreach: [nodes, techs, carriers, costs]
    where: >-
      any(piecewise_cost_investment_x, over=breakpoints) AND 
      any(piecewise_cost_investment_y, over=breakpoints)
    unit: cost
    default: 0
    bounds:
      min: 0
      max: .inf
piecewise_constraints:
  piecewise_costs:
    description: >
      Set investment cost values along a piecewise curve 
      using special ordered sets of type 2 (SOS2).
    foreach: [nodes, techs, carriers, costs]
    where: piecewise_cost_investment
    x_expression: flow_cap
    x_values: piecewise_cost_investment_x
    y_expression: piecewise_cost_investment
    y_values: piecewise_cost_investment_y
  \end{yamlcode}
  \caption{Example of piecewise constraints in Calliope YAML mathematics syntax.}
  \label{lst:piecewise}
\end{listing}

\clearpage

\section{Mathematics of the two case studies}

\subsection{Tracking greenhouse gas emissions beyond \ce{CO2}}

\subsubsection{Added parameters}\label{sec:slcp-parameters}

\begin{yamlcode}
parameters:
  cc_rate:
    default: .nan
    description: Post-combustion capture rate of power plants
    unit: unitless
  cc_heat_per_co2:
    default: 0
    description: Heat per unit of captured CO2
    unit: energy / mass
  cc_elec_per_co2:
    default: 0
    description: Electricity per unit of captured CO2
    unit: energy / mass
  cc_boiler_eff:
    default: .nan
    description: Boiler efficiency in a carbon capture unit
    unit: unitless
  gwp:
    default: 0
    description: GWP of an emitted gas at a chosen horizon
    unit: unitless
  ghg_cap:
    default: .nan
    description: System-wide annual GHG budget
    unit: mass
  co2_per_mass:
    default: 0
    description: Carbon in an emitted gas, as CO2 mass per mass
    unit: mass / mass
  co2_intensity:
    default: 0
    description: CO2 intensity of a carrier, as CO2 mass per energy
    unit: cost / energy
  leak_in:
    default: 0
    description: Observed leakage, as a share of a consumed carrier
    unit: unitless
  leak_in_ref:
    default: 0
    description: Reference leakage, as a share of a consumed carrier
    unit: unitless
  leak_out:
    default: 0
    description: Observed leakage, per unit of a produced carrier
    unit: unitless
  leak_out_ref:
    default: 0
    description: Reference leakage, per unit of a produced carrier
    unit: unitless
  mass_per_energy:
    default: 0
    description: Mass per energy for an emitted gas
    unit: mass / energy
\end{yamlcode}

\subsubsection{Post-combustion carbon capture formulae}

\begin{equation}
\resizebox{\ifdim\width>\linewidth 0.95\linewidth\else\width\fi}{!}{$
\begin{array}{l}
    \forall{}
    \text{ n }\negthickspace \in \negthickspace\text{ nodes, }
    \text{ t }\negthickspace \in \negthickspace\text{ techs, }
    \text{ k }\negthickspace \in \negthickspace\text{ carriers, }
    \text{ s }\negthickspace \in \negthickspace\text{ timesteps }
    \!\!,\\
    \text{if } (\exists (\textit{cc\_rate}_\text{t}) \land \exists (\textit{cc\_boiler\_eff}_\text{t,k}) \land \exists (\textit{carrier\_in}_\text{n,t,k}))\!\!:\\[2em]
    \quad \mathbf{cc\_boiler\_fuel}_{n,t,k,s} = \frac{ \textit{cc\_heat\_per\_co2}_\text{t} }{ \textit{cc\_boiler\_eff}_\text{t,k} } \times \textbf{flow\_out}_\text{n,t,k=carbon\_dioxide,s}
\end{array}
$}
\label{eq:cc_boiler_eff}
\end{equation}

\begin{equation}
\resizebox{\ifdim\width>\linewidth 0.95\linewidth\else\width\fi}{!}{$
\begin{array}{l}
    \forall{}
    \text{ n }\negthickspace \in \negthickspace\text{ nodes, }
    \text{ t }\negthickspace \in \negthickspace\text{ techs, }
    \text{ k }\negthickspace \in \negthickspace\text{ carriers, }
    \text{ s }\negthickspace \in \negthickspace\text{ timesteps }
    \!\!,\\
    \text{if } (\exists (\textit{cc\_rate}_\text{t}) \land \exists (\textit{cc\_elec\_per\_co2}_\text{t}) \land \text{carriers}\mathord{==}\text{electricity})\!\!:\\[2em]
    \quad \mathbf{cc\_elec\_use}_{n,t,k,s} = \textit{cc\_elec\_per\_co2}_\text{t} \times \textbf{flow\_out}_\text{n,t,k=carbon\_dioxide,s}
\end{array}
$}
\label{eq:cc_elec_use}
\end{equation}

\begin{equation}
\resizebox{\ifdim\width>\linewidth 0.95\linewidth\else\width\fi}{!}{$
\begin{array}{l}
    \forall{}
    \text{ n }\negthickspace \in \negthickspace\text{ nodes, }
    \text{ t }\negthickspace \in \negthickspace\text{ techs, }
    \text{ k }\negthickspace \in \negthickspace\text{ carriers, }
    \text{ s }\negthickspace \in \negthickspace\text{ timesteps }
    \!\!,\\
    \text{if } (\exists (\textit{carrier\_out}_\text{n,t,k}))\!\!:\\[2em]
    \quad \textbf{flow\_out}_\text{n,t,k,s} + \textbf{cc\_elec\_use}_\text{n,t,k,s} \leq \textbf{flow\_cap}_\text{n,t,k} \times \textit{timestep\_resolution}_\text{s}
\end{array}
$}
\label{eq:flow_out_max_cc}
\end{equation}

\begin{equation}
\resizebox{\ifdim\width>\linewidth 0.95\linewidth\else\width\fi}{!}{$
\begin{array}{l}
    \forall{}
    \text{ n }\negthickspace \in \negthickspace\text{ nodes, }
    \text{ t }\negthickspace \in \negthickspace\text{ techs, }
    \text{ c }\negthickspace \in \negthickspace\text{ costs, }
    \text{ s }\negthickspace \in \negthickspace\text{ timesteps }
    \!\!,\\
    \text{if } (\exists (\textit{cc\_rate}_\text{t}) \land \text{costs}\mathord{==}\text{co2})\!\!:\\[2em]
    \quad ((1 - \textit{cc\_rate}_\text{t}) \times \textbf{flow\_out}_\text{n,t,k=carbon\_dioxide,s}) \times \textit{co2\_intensity}_\text{k=carbon\_dioxide}\\
    \qquad {} = \textit{cc\_rate}_\text{t} \times \textbf{co2\_emitted}_\text{n,t,c,s}
\end{array}
$}
\label{eq:cc_balance}
\end{equation}

\begin{equation}
\resizebox{\ifdim\width>\linewidth 0.95\linewidth\else\width\fi}{!}{$
\begin{array}{l}
    \forall{}
    \text{ n }\negthickspace \in \negthickspace\text{ nodes, }
    \text{ t }\negthickspace \in \negthickspace\text{ techs, }
    \text{ s }\negthickspace \in \negthickspace\text{ timesteps }
    \!\!,\\
    \text{if } (\textit{base\_tech}_\text{t}\mathord{==}\text{conversion} \land \neg (\textit{include\_storage}_\text{t}\mathord{==}\text{true}))\!\!:\\[2em]
    \quad \text{if } (\neg (\exists (\textit{cc\_rate}_\text{t})))\!\!:\\
    \qquad \sum\limits_{\substack{\text{k} \in \text{carriers}}} (\textbf{flow\_out\_inc\_eff}_\text{n,t,k,s}) = \sum\limits_{\substack{\text{k} \in \text{carriers}}} (\textbf{flow\_in\_inc\_eff}_\text{n,t,k,s})\\[2em]
    \quad \text{if } (\exists (\textit{cc\_rate}_\text{t}))\!\!:\\
    \qquad \textbf{flow\_out\_inc\_eff}_\text{n,t,k=electricity,s} = \sum\limits_{\substack{\text{k} \in \text{carriers}}} (\textbf{flow\_in\_inc\_eff}_\text{n,t,k,s})
\end{array}
$}
\label{eq:balance_conversion}
\end{equation}

\subsubsection{Emission of SLCPs formulae}

\begin{equation}
\resizebox{\ifdim\width>\linewidth 0.95\linewidth\else\width\fi}{!}{$
\begin{array}{l}
    \forall{}
    \text{ n }\negthickspace \in \negthickspace\text{ nodes, }
    \text{ t }\negthickspace \in \negthickspace\text{ techs, }
    \text{ k }\negthickspace \in \negthickspace\text{ carriers }
    \!\!,\\
    \text{if } (\bigvee\limits_{\substack{\text{c} \in \text{costs}}} (\exists (\textit{leak\_in}_\text{t,k,c})) \lor \bigvee\limits_{\substack{\text{c} \in \text{costs}}} (\exists (\textit{leak\_in\_ref}_\text{t,k,c})))\!\!:\\[2em]
    \quad \mathbf{leak\_factor\_in}_{n,t,k} = \frac{ (1 - \sum\limits_{\substack{\text{c} \in \text{costs}}} (\textit{leak\_in}_\text{t,k,c})) }{ (1 - \sum\limits_{\substack{\text{c} \in \text{costs}}} (\textit{leak\_in\_ref}_\text{t,k,c})) }
\end{array}
$}
\label{eq:leak_factor_in}
\end{equation}

\begin{equation}
\resizebox{\ifdim\width>\linewidth 0.95\linewidth\else\width\fi}{!}{$
\begin{array}{l}
    \forall{}
    \text{ n }\negthickspace \in \negthickspace\text{ nodes, }
    \text{ t }\negthickspace \in \negthickspace\text{ techs, }
    \text{ k }\negthickspace \in \negthickspace\text{ carriers }
    \!\!,\\
    \text{if } (\bigvee\limits_{\substack{\text{c} \in \text{costs}}} (\exists (\textit{leak\_out}_\text{t,k,c})) \lor \bigvee\limits_{\substack{\text{c} \in \text{costs}}} (\exists (\textit{leak\_out\_ref}_\text{t,k,c})))\!\!:\\[2em]
    \quad \mathbf{leak\_factor\_out}_{n,t,k} = \frac{ (1 + \sum\limits_{\substack{\text{c} \in \text{costs}}} (\textit{leak\_out}_\text{t,k,c})) }{ (1 + \sum\limits_{\substack{\text{c} \in \text{costs}}} (\textit{leak\_out\_ref}_\text{t,k,c})) }
\end{array}
$}
\label{eq:leak_factor_out}
\end{equation}

\begin{equation}
\resizebox{\ifdim\width>\linewidth0.95\linewidth\else\width\fi}{!}{$
\begin{array}{l}
    \forall\ 
    \text{n} \in \text{nodes},\ 
    \text{t} \in \text{techs},\ 
    \text{k} \in \text{carriers},\ 
    \text{s} \in \text{timesteps},\\
    \text{if } (\textbf{flow\_in}_\text{n,t,k,s})\!\!:\\[2em]
    \quad \text{if } (\textit{base\_tech}_\text{t}\mathord{==}\text{transmission})\!\!:\\
    \qquad \mathbf{flow\_in\_inc\_eff}_{n,t,k,s} = \textbf{flow\_in}_\text{n,t,k,s} \times \textit{flow\_in\_eff}_\text{t} \times (\textit{flow\_in\_eff\_per\_distance}^{\textit{distance}_\text{t}})\\[2em]
    \quad \text{if } (\neg (\textit{base\_tech}_\text{t}\mathord{==}\text{transmission}))\!\!:\\
    \qquad \mathbf{flow\_in\_inc\_eff}_{n,t,k,s} = ((\textbf{flow\_in}_\text{n,t,k,s} - \textbf{cc\_boiler\_fuel}_\text{n,t,k,s}) \times \textit{flow\_in\_eff}_\text{t}) \times \textbf{leak\_factor\_in}_\text{n,t,k}
\end{array}
$}
\label{eq:flow_in_inc_eff}
\end{equation}

\begin{equation}
\resizebox{\ifdim\width>\linewidth 0.95\linewidth\else\width\fi}{!}{$
\begin{array}{l}
    \forall{}
    \text{ n }\negthickspace \in \negthickspace\text{ nodes, }
    \text{ t }\negthickspace \in \negthickspace\text{ techs, }
    \text{ k }\negthickspace \in \negthickspace\text{ carriers, }
    \text{ s }\negthickspace \in \negthickspace\text{ timesteps }
    \!\!,\\
    \text{if } (\textbf{flow\_out}_\text{n,t,k,s})\!\!:\\[2em]
    \quad \text{if } (\textit{base\_tech}_\text{t}\mathord{==}\text{transmission})\!\!:\\
    \qquad \mathbf{flow\_out\_inc\_eff}_{n,t,k,s} = \frac{ \textbf{flow\_out}_\text{n,t,k,s} }{ (\textit{flow\_out\_eff}_\text{t} \times (\textit{flow\_out\_eff\_per\_distance}_\text{t}^{\textit{distance}_\text{t}})) }\\[2em]
    \quad \text{if } (\neg (\textit{base\_tech}_\text{t}\mathord{==}\text{transmission}))\!\!:\\
    \qquad \mathbf{flow\_out\_inc\_eff}_{n,t,k,s} =(\frac{ (\textbf{flow\_out}_\text{n,t,k,s} + \textbf{cc\_elec\_use}_\text{n,t,k,s}) }{ \textit{flow\_out\_eff}_\text{t} }) \times \textbf{leak\_factor\_out}_\text{n,t,k}
\end{array}
$}
\label{eq:flow_out_inc_eff}
\end{equation}

\subsubsection{Carbon stoichiometry formulae}

\begin{equation}
\resizebox{\ifdim\width>\linewidth 0.95\linewidth\else\width\fi}{!}{$
\begin{array}{l}
    \forall{}
    \text{ n }\negthickspace \in \negthickspace\text{ nodes, }
    \text{ t }\negthickspace \in \negthickspace\text{ techs, }
    \text{ c }\negthickspace \in \negthickspace\text{ costs, }
    \text{ s }\negthickspace \in \negthickspace\text{ timesteps }
    \!\!,\\
    \text{if } (\textit{base\_tech}_\text{t}\mathord{==}\text{conversion} \land (\bigvee\limits_{\substack{\text{k} \in \text{carriers}}} (\exists (\textit{leak\_in}_\text{t,k,c})) \lor \bigvee\limits_{\substack{\text{k} \in \text{carriers}}} (\exists (\textit{leak\_out}_\text{t,k,c}))))\!\!:\\[2em]
    \quad \textbf{cost\_leakage}_{n,t,c,s} = \textit{mass\_per\_energy}_\text{c} \times (\sum\limits_{\substack{\text{k} \in \text{carriers}}} (\textit{leak\_in}_\text{t,k,c} \times (\textbf{flow\_in}_\text{n,t,k,s} - \textbf{cc\_boiler\_fuel}_\text{n,t,k,s}))\\
    \qquad {} + \sum\limits_{\substack{\text{k} \in \text{carriers}}} (\textit{leak\_out}_\text{t,k,c} \times \textbf{flow\_out}_\text{n,t,k,s}))
\end{array}
$}
\label{eq:cost_leakage}
\end{equation}

\begin{equation}
\resizebox{\ifdim\width>\linewidth 0.95\linewidth\else\width\fi}{!}{$
\begin{array}{l}
    \forall{}
    \text{ n }\negthickspace \in \negthickspace\text{ nodes, }
    \text{ t }\negthickspace \in \negthickspace\text{ techs, }
    \text{ s }\negthickspace \in \negthickspace\text{ timesteps }
    \!\!,\\
    \text{if } (\textit{base\_tech}_\text{t}\mathord{==}\text{conversion})\!\!:\\[2em]
    \quad \mathbf{leaked\_carbon}_{n,t,s} = \sum\limits_{\substack{\text{c} \in \text{costs}}} (\textbf{cost\_leakage}_\text{n,t,c,s} \times \textit{co2\_per\_mass}_\text{c})
\end{array}
$}
\label{eq:leaked_carbon}
\end{equation}

\begin{equation}
\resizebox{\ifdim\width>\linewidth 0.95\linewidth\else\width\fi}{!}{$
\begin{array}{l}
    \forall{}
    \text{ n }\negthickspace \in \negthickspace\text{ nodes, }
    \text{ t }\negthickspace \in \negthickspace\text{ techs, }
    \text{ c }\negthickspace \in \negthickspace\text{ costs, }
    \text{ s }\negthickspace \in \negthickspace\text{ timesteps }
    \!\!,\\
    \text{if } (\textit{base\_tech}_\text{t}\mathord{==}\text{conversion} \land \text{costs}\mathord{==}\text{co2})\!\!:\\[2em]
    \quad \mathbf{co2\_emitted}_{n,t,c,s} = \sum\limits_{\substack{\text{k} \in \text{carriers}}} (\textit{co2\_intensity}_\text{k} \times \textbf{flow\_in}_\text{n,t,k,s})\\
    \qquad {} - \sum\limits_{\substack{\text{k} \in \text{carriers}}} (\textit{co2\_intensity}_\text{k} \times \textbf{flow\_out}_\text{n,t,k,s}) - \textbf{leaked\_carbon}_\text{n,t,s}
\end{array}
$}
\label{eq:co2_emitted}
\end{equation}

\subsubsection{GWP horizon formulae}

\begin{equation}
\resizebox{\ifdim\width>\linewidth 0.95\linewidth\else\width\fi}{!}{$
\begin{array}{l}
    \forall{}
    \text{ n }\negthickspace \in \negthickspace\text{ nodes, }
    \text{ t }\negthickspace \in \negthickspace\text{ techs, }
    \text{ c }\negthickspace \in \negthickspace\text{ costs, }
    \text{ s }\negthickspace \in \negthickspace\text{ timesteps }
    \!\!,\\
    \text{if } (\exists (\textit{cost\_export}) \lor \exists (\textit{cost\_flow\_in}_\text{t,c,k}) \lor \exists (\textit{cost\_flow\_out}_\text{t,c,k,n}) \lor{}\\
    \qquad \exists (\textit{cost\_source\_use}_\text{t,c}) \lor \textbf{cost\_leakage}_\text{n,t,c,s} \lor \textbf{co2\_emitted}_\text{n,t,c,s})\!\!:\\[2em]
    \quad \text{if } (\textit{base\_tech}_\text{t}\mathord{==}\text{supply})\!\!:\\
    \qquad \mathbf{cost\_operation\_variable}_{n,t,c,s} = \textit{timestep\_weights}_\text{s} \\
    \qquad \times (\sum\limits_{\substack{\text{k} \in \text{carriers}}} (\textit{cost\_export} \times \textbf{flow\_export})\\
    \qquad\qquad {} + \sum\limits_{\substack{\text{k} \in \text{carriers}}} (\textit{cost\_flow\_out}_\text{t,c,k,n} \times \textbf{flow\_out}_\text{n,t,k,s})\\
    \qquad\qquad {} + \textit{cost\_source\_use}_\text{t,c} \times \textbf{source\_use}_\text{n,t,s}\\
    \qquad\qquad {} + \textbf{cost\_leakage}_\text{n,t,c,s} + \textbf{co2\_emitted}_\text{n,t,c,s})\\[2em]
    \quad \text{if } (\neg (\textit{base\_tech}_\text{t}\mathord{==}\text{supply}))\!\!:\\
    \qquad \mathbf{cost\_operation\_variable}_{n,t,c,s} = \textit{timestep\_weights}_\text{s} \\ 
    \qquad \times (\sum\limits_{\substack{\text{k} \in \text{carriers}}} (\textit{cost\_export} \times \textbf{flow\_export})\\
    \qquad\qquad {} + \sum\limits_{\substack{\text{k} \in \text{carriers}}} (\textit{cost\_flow\_out}_\text{t,c,k,n} \times \textbf{flow\_out}_\text{n,t,k,s})\\
    \qquad\qquad {} + \sum\limits_{\substack{\text{k} \in \text{carriers}}} (\textit{cost\_flow\_in}_\text{t,c,k} \times \textbf{flow\_in}_\text{n,t,k,s})\\
    \qquad\qquad {} + \textbf{cost\_leakage}_\text{n,t,c,s} + \textbf{co2\_emitted}_\text{n,t,c,s})
\end{array}
$}
\label{eq:cost_operation_variable}
\end{equation}

\begin{equation}
\resizebox{\ifdim\width>\linewidth 0.95\linewidth\else\width\fi}{!}{$
\begin{array}{l}
    \text{if } (\exists (\textit{ghg\_cap}))\!\!:\\[2em]
    \quad \sum\limits_{\substack{\text{n} \in \text{nodes} \\ \text{t} \in \text{techs} \\ \text{c} \in \text{costs}}} (\textbf{cost}_\text{n,t,c} \times \textit{gwp}_\text{c}) \leq \textit{ghg\_cap}
\end{array}
$}
\label{eq:ghg_cost_max}
\end{equation}

\subsection{Investment pathways}

\subsubsection{Available capacity}
\begin{equation}
\resizebox{\ifdim\width>\linewidth0.95\linewidth\else\width\fi}{!}{$
\begin{array}{l}
    \forall{}
    \text{ n }\negthickspace \in \negthickspace\text{ nodes, }
    \text{ t }\negthickspace \in \negthickspace\text{ techs, }
    \text{ y }\negthickspace \in \negthickspace\text{ years }
    \!\!,\\
    \text{if } ((\textit{base\_tech}_\text{t}\mathord{==}\text{supply} \lor \textit{base\_tech}_\text{t}\mathord{==}\text{conversion}) \land \neg (\textit{asset\_type}_\text{t}\mathord{==}\text{commodity}))\!\!:\\[2em]
    \quad \mathbf{available\_cap}_{n,t,y} = \textit{forced\_retirement\_mask} \times \\
    \quad (\textit{existing\_cap}_\text{n,t,y} + \sum\limits_{\substack{\text{k} \in \text{carriers} \\ \text{d} \in \text{decision\_years}}} (\textit{commissioning\_profile}_\text{t,d,y} \times \textbf{flow\_cap}_\text{n,t,k,d}))\\
\end{array}
$}
\label{eq:av_cap}
\end{equation}

\subsubsection{Operational capacity}
\begin{equation}
\resizebox{\ifdim\width>\linewidth0.95\linewidth\else\width\fi}{!}{$
\begin{array}{l}
    \forall{}
    \text{ n }\negthickspace \in \negthickspace\text{ nodes, }
    \text{ t }\negthickspace \in \negthickspace\text{ techs, }
    \text{ s }\negthickspace \in \negthickspace\text{ timesteps }
    \!\!,\\
    \text{if } (\textit{base\_tech}_\text{t}\mathord{==}\text{supply} \lor \textit{base\_tech}_\text{t}\mathord{==}\text{conversion} \lor \textit{base\_tech}_\text{t}\mathord{==}\text{transmission})\!\!:\\[2em]
    \quad \text{if } (\textit{asset\_type}_\text{t}\mathord{==}\text{commodity} \lor \textit{base\_tech}_\text{t}\mathord{==}\text{transmission})\!\!:\\
    \qquad \mathbf{operational\_cap}_{n,t,y} = \textit{flow\_cap\_max}_\text{n,t}\\[2em]
    \quad \text{if } (\neg (\textit{asset\_type}_\text{t}\mathord{==}\text{commodity}) \land (\textit{base\_tech}_\text{t}\mathord{==}\text{supply} \lor \textit{base\_tech}_\text{t}\mathord{==}\text{conversion}))\!\!:\\
    \qquad \mathbf{operational\_cap}_{n,t,y} = \sum\limits_{\substack{\text{y} \in \text{years}}} ((\textbf{available\_cap}_\text{n,t,y} \text{if } \textit{year\_mask}_\text{y,s} == True))\\[2em]
\end{array}
$}
\label{eq:op_cap}
\end{equation}

\subsubsection{Updated flow out constraint}
\begin{equation}
\resizebox{\ifdim\width>\linewidth0.95\linewidth\else\width\fi}{!}{$
\begin{array}{l}
    \forall{}
    \text{ n }\negthickspace \in \negthickspace\text{ nodes, }
    \text{ t }\negthickspace \in \negthickspace\text{ techs, }
    \text{ k }\negthickspace \in \negthickspace\text{ carriers, }
    \text{ s }\negthickspace \in \negthickspace\text{ timesteps }
    \!\!,\\
    \text{if } (\exists (\textit{carrier\_out}_\text{n,t,k}) \land (\textit{base\_tech}_\text{t}\mathord{==}\text{supply} \lor \textit{base\_tech}_\text{t}\mathord{==}\text{conversion} \lor \textit{base\_tech}_\text{t}\mathord{==}\text{transmission}))\!\!:\\[2em]
    \quad \textbf{flow\_out}_\text{n,t,k,s} \leq \textbf{operational\_cap}_\text{n,t,s} \times \textit{timestep\_resolution}_\text{s} \times \textit{flow\_out\_parasitic\_eff}\\
\end{array}
$}
\label{eq:flow_out_max_op_cap}
\end{equation}

\subsubsection{Financial formulation}\label{sec:npc}

\begin{yamlcode}
parameters:
  existing_cap:
    description: >-
      Baseline capacity physically available in each year (0 after the end of the lifetime)
    default: 0
    unit: power
  commissioning_profile:
    description: >-
      Fraction of an investment decided in 'decision_year' that is available in 'year'
    default: 0
    unit: unitless
  wacc:
    description: Technology-specific weighted average cost of capital
    unit: unitless
  system_discount_rate:
    description: System-wide discount rate
    default: 0.05
    unit: unitless
  years_elapsed:
    description: Number of years since the base year
    unit: unitless
  day_weight:
    description: >-
        Number of original days represented by each timestep's representative day
        (1 for full years)
    default: 1
    unit: unitless
  forced_retirement_mask:
    description: Physical availability before an exogenous-imposed closure
    default: 1
    unit: unitless

lookups:
  asset_type:
    description: Defines if a technology is a 'commodity' technology (fuels) or not.
    dtype: string
  year_mask:
    description: Association between physical year and timestep
    dtype: bool
    default: false

global_expressions:
  # Disable standard Calliope cost accounting.
  # Investment and operating costs are evaluated through the
  # custom multi-period net present cost formulation.
  cost:
    active: false
  cost_investment_annualised:
    active: false
  cost_operation_fixed:
    active: false
  # Extend economic global expressions' dimensions and define new ones.
  cost_investment_flow_cap:
    foreach: [nodes, techs, carriers, costs, decision_years]
  cost_investment_purchase:
    foreach: [nodes, techs, costs, decision_years]
  cost_investment:
    foreach: [nodes, techs, costs, decision_years]
  discount_factor:
    foreach: [years]
    order: 0
    equations:
      - expression: >-
          1 / ((1 + system_discount_rate) ** years_elapsed)
  capital_recovery_factor:
    foreach: [techs]
    where: wacc AND lifetime
    order: 0
    equations:
      - where: wacc == 0
        expression: 1 / lifetime
      - where: wacc > 0
        expression: >-
          (wacc * ((1 + wacc) ** lifetime))
          / (((1 + wacc) ** lifetime) - 1)
  new_annual_capital_cost:
    description: Annuity of the investment decided in each decision epoch
    foreach: [nodes, techs, costs, decision_years]
    where: cost_investment AND NOT (asset_type == commodity)
    default: 0
    order: 10
    equations:
      - expression: cost_investment * capital_recovery_factor
  annual_capital_cost:
    description: Annual capital cost, paid from the first year after the investment decision
    foreach: [nodes, techs, costs, years]
    where: (base_tech == supply OR base_tech == conversion) AND NOT (asset_type == commodity)
    default: 0
    order: 20
    equations:
      - expression: sum(commissioning_profile * new_annual_capital_cost, over=decision_years)
  annual_fixed_cost:
    foreach: [nodes, techs, costs, years]
    where: (base_tech == supply OR base_tech == conversion) AND NOT (asset_type == commodity)
    default: 0
    equations:
      - expression: cost_om_annual * available_cap
  cost_operation_variable:
    equations:
      - expression: day_weight * ($cost_export + $cost_flow_out + $cost_flow_in)
  operating_cost_weight:
    foreach: [timesteps]
    equations:
    - expression: sum(where(discount_factor, year_mask),over=years)
  npc_cost:
    foreach: [nodes, techs, costs]
    where: base_tech==supply OR base_tech == conversion OR base_tech == demand
    default: 0
    order: 30
    equations:
    - expression: >-
        sum( (annual_capital_cost + annual_fixed_cost) 
        * discount_factor,  over=years)  
        + sum( cost_operation_variable  * operating_cost_weight,  over=timesteps)

objectives:
  # Disable the standard Calliope optimisation objective.
  min_cost_optimisation:
    active: false
  # Introduce one that utilises our reformulated costs.
  min_npc:
    sense: minimise
    equations:
    - expression: sum(npc_cost[costs=monetary], over=[nodes, techs])

\end{yamlcode}
\end{document}